\PassOptionsToPackage{table}{xcolor}
\RequirePackage{fix-cm}
\documentclass{fairmeta}

\usepackage[round,authoryear]{natbib}
\usepackage{titlesec}
\titleformat*{\section}{\Large\sffamily\bfseries}
\titleformat*{\subsection}{\large\sffamily\bfseries}
\titleformat*{\subsubsection}{\normalsize\sffamily\bfseries}
\titlespacing*{\section}{0pt}{14pt plus 2pt}{7pt}
\titlespacing*{\subsection}{0pt}{12pt plus 2pt}{5pt}
\titlespacing*{\paragraph}{0pt}{5pt}{.6em}
\usepackage{amsmath,amssymb}
\usepackage{booktabs,array}
\usepackage{longtable}

\usepackage{xcolor}
\definecolor{gatetreeblue}{HTML}{EAF3FC}
\definecolor{promptteal}{HTML}{93BFC1}
\usepackage{multirow}
\usepackage{placeins}
\usepackage{etoc}
\usepackage{float}

\usepackage{algorithm}
\usepackage{algpseudocode}
\floatstyle{ruled}
\restylefloat{algorithm}

\algrenewcommand{\algorithmicrequire}{\textbf{Input:}}
\algrenewcommand{\algorithmicensure}{\textbf{Output:}}

\usepackage{graphicx}

\usepackage{capt-of}
\usepackage{microtype}
\usepackage{xurl}
\usepackage{hyperref}
\hypersetup{colorlinks=true,allcolors=metablue}
\AddToHook{env/table/begin}{\setlength{\belowcaptionskip}{6pt}}

\newcommand{\contactmark}{\raisebox{-0.08ex}{\scalebox{0.86}{\faEnvelope}}}
\title{GateTree: Gated Context Sharing for Adaptive\\Multi-Agent Collaboration}
\author[1,2,3\(\ast\)]{Chen Han}
\author[1,2]{Xijin Tang}
\author[3,\contactmark]{Wenxiang Jiao}
\author[3]{Yuan Lu}
\author[3]{Guo Yi}
\affiliation[1]{State Key Laboratory of Mathematical Sciences, Academy of Mathematics and Systems Science, Chinese~Academy~of~Sciences}
\affiliation[2]{School of Advanced Interdisciplinary Sciences, University~of~Chinese~Academy~of~Sciences}
\affiliation[3]{Xiaohongshu~Inc.}
\contribution[\(\ast\)]{Work done during internship at Xiaohongshu Inc.}
\contribution[\contactmark]{Corresponding author}
\metadata[Contact:]{\href{mailto:hanshenmesen@163.com}{hanshenmesen@163.com}, \href{mailto:wenxiangjiaonju@gmail.com}{wenxiangjiaonju@gmail.com}}
\metadata[Code:]{\href{https://github.com/hanshenmesen/GateTree}{https://github.com/hanshenmesen/GateTree}}
\hypersetup{
  pdftitle={GateTree: Gated Context Sharing for Adaptive Multi-Agent Collaboration},
  pdfauthor={Chen Han, Xijin Tang, Wenxiang Jiao, Yuan Lu, Guo Yi}
}

\newcommand{\meanstd}[2]{#1{\fontsize{8.5}{10}\selectfont\,\(\pm\)\,#2}}

\newcolumntype{L}[1]{w{l}{\dimexpr#1\linewidth-2\tabcolsep\relax}}
\newcolumntype{R}[1]{w{r}{\dimexpr#1\linewidth-2\tabcolsep\relax}}
\begin{document}
\etocdepthtag.toc{main}

\raggedbottom
\renewcommand{\topfraction}{0.95}
\renewcommand{\textfraction}{0.05}
\renewcommand{\floatpagefraction}{0.85}

\abstract{%
Parallel multi-agent systems share intermediate findings to coordinate
different solution paths. As these paths evolve, however, shared information
can become outdated or inapplicable, propagating unsupported assumptions
and causing redundant work. Effective collaboration requires selecting
information that remains relevant to each branch and adapting its plan
accordingly. We introduce GateTree, a multi-agent framework that couples
shared-context management with adaptive planning. GateTree maintains two
concurrent branches with complementary conservative and exploratory
strategies. A GateAgent checks the provenance and scope of shared records
and selects context for each branch. An adaptive planner then uses this
context and execution feedback to revise branch objectives and verification
targets, preserving useful progress while addressing unresolved requirements.
Across SWE-bench Pro, text-only HLE, and GAIA2, GateTree achieves
the highest average Pass@2 under both backbone models while reducing
cost by an average of 30.17\%
relative to each setting's strongest Pass@2 baseline. Replacing active context management with passive sharing reduces Pass@2
by 11.67 points across three ablation runs. Further analysis shows that
selective delivery is most beneficial for long contexts with sparse relevant
evidence, whereas full-context delivery can be more effective when relevant
evidence is dense.
}
\maketitle

\section{Introduction}

Parallel multi-agent systems pursue different solution paths for the same
task and share intermediate findings to build on one another's progress
\citep{mao2026delm,hu2026agentfugue}. As agents revise their hypotheses and
candidate solutions, however, the applicability of these findings changes.
Evidence supporting one branch may be outdated or rest on assumptions
rejected by another. Shared information therefore has value only in
relation to the recipient's current state and intended actions.
Effective coordination requires deciding which evidence remains applicable
and how it should shape each branch's next decision.

Existing frameworks organize collaboration through roles, communication,
and delegation. CAMEL and AutoGen support role-based cooperation and
agent conversations \citep{li2023camel,wu2024autogen}, while AOrchestra
delegates subtasks to agents with tailored instructions, context, tools,
and models \citep{ruan2026aorchestra}. Among concurrent systems, DeLM
coordinates workers through verified shared progress and a task queue
\citep{mao2026delm}, and AgentFugue provides selective access to teammate
reasoning episodes \citep{hu2026agentfugue}. These mechanisms make peer
progress available for collaboration. A central challenge is maintaining
the connection between that progress and evolving branch decisions:
shared evidence should guide plan revision, while the revised plan
should determine which evidence to deliver next. This feedback loop
places evidence applicability and adaptive planning at the center of
coordination.

\begin{figure}[!t]
\centering
\includegraphics[width=\linewidth]{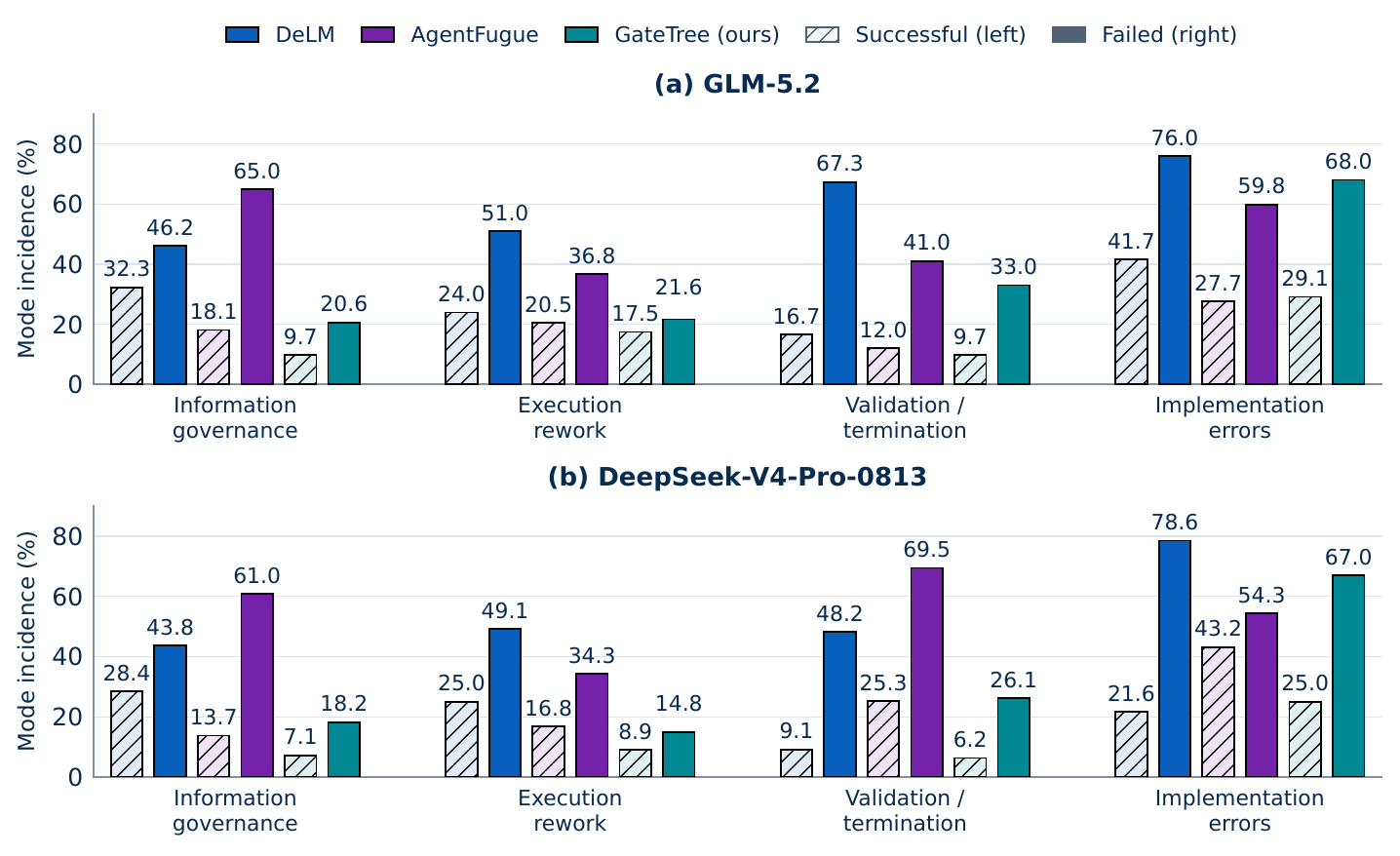}
\caption{Failure-mode incidence on 200 SWE-bench Pro tasks with two
backbone models. GateTree has the lowest incidence in all three
coordination categories, including information governance, execution rework,
and validation or termination, across both models and outcome groups.
The fourth category captures implementation errors during model execution.}

\label{fig:motivation}
\end{figure}

Software repair makes this dependency concrete. A passing test supports
the tested patch; its relevance must be reassessed when the patch changes
or another branch develops a different candidate. Even applicable evidence
must be translated into action. AgentFugue reports a case in which agents
converge on an answer despite disqualifying evidence in the shared hub
\citep{hu2026agentfugue}. In fact-checking experiments, denser communication
networks can increase the risk of confident but incorrect consensus
\citep{han2027conformity}. Coordination must therefore preserve the scope
of shared findings and carry their implications into execution and
verification. Our trajectory analysis further exposes this challenge.
Across two models and three frameworks on the same 200 SWE-bench Pro
tasks, we identify information-governance problems, execution rework,
validation or termination problems, and implementation errors in both
successful and failed trajectories (Figure~\ref{fig:motivation}).
The first three categories concern framework coordination; the last
concerns implementation during model execution. These findings motivate
a framework that manages shared evidence and branch plans as interdependent
parts of the execution process.

We introduce GateTree, a framework that integrates shared-context
management with adaptive planning across two persistent branches
(Figure~\ref{fig:overview}). Its central mechanism is a feedback loop
between evidence selection and plan revision. A task-local GateAgent
checks record provenance and scope, maintains record states, and selects
evidence for each recipient. The Planner combines this evidence with
execution feedback to revise objectives, assumptions, and verification
targets; the updated plan then guides subsequent evidence delivery.
A conservative branch refines the best-supported candidate, while an
exploratory branch investigates alternatives. This design turns shared
progress and unresolved failures into concrete planning decisions,
allowing branches to build on peer findings while preserving distinct
candidate solutions and separate submissions.

Our contributions are threefold:
\begin{list}{\textbullet}{%
    \setlength{\leftmargin}{1.2em}%
    \setlength{\labelwidth}{0.5em}%
    \setlength{\labelsep}{0.5em}%
    \setlength{\rightmargin}{0pt}%
    \setlength{\itemindent}{0pt}%
    \setlength{\listparindent}{0pt}%
    \setlength{\topsep}{3pt}%
    \setlength{\partopsep}{0pt}%
    \setlength{\itemsep}{3pt}%
    \setlength{\parsep}{0pt}%
}
\raggedright
\item We introduce GateTree, a multi-agent framework that
couples evidence selection and plan revision in a feedback
loop: shared evidence guides each branch's next objective
and verification targets, while the revised plan determines
which evidence to deliver next. Conservative and exploratory
branches use this loop to reuse progress while preserving
distinct solution paths.

\item GateAgent makes shared-evidence applicability explicit
and recipient-dependent. It separates record admission and
lifecycle management from delivery-time eligibility, checking
provenance and scope against each branch's current state.
This separation allows a finding to remain available to
branches for which it is valid while excluding it from those
for which it no longer applies.

\item Experiments on three benchmarks with two backbone models
demonstrate the highest benchmark-averaged Pass@2 under both
backbones, with an average cost reduction of 30.17\% relative
to each setting's strongest Pass@2 baseline. Factorial ablations
show that managed context amplifies the benefit of adaptive
planning, while controlled studies identify the conditions
where selective delivery is most effective.
\end{list}

\section{Related Work}
\label{sec:related}

\paragraph{Multi-agent collaboration and orchestration.}
Multi-agent systems coordinate specialized agents through structured
communication and delegation. CAMEL and AutoGen support configurable,
role-based interaction \citep{li2023camel,wu2024autogen}. Agents adopt
distinct roles in evidence-based debates over disputed claims
\citep{han2026ed2d} and in software development with MetaGPT and ChatDev
\citep{hong2024metagpt,qian2024chatdev}. THREAD and AOrchestra support
more flexible delegation through recursive reasoning threads and
task-specific sub-agents
\citep{schroeder2025thread,ruan2026aorchestra}.
Most closely related to our work, DeLM coordinates concurrent agents
through verified progress and dependency-aware task management
\citep{mao2026delm}, and AgentFugue enables selective access to teammate
reasoning episodes \citep{hu2026agentfugue}. GateTree addresses the
changing applicability of that progress: as concurrent branches develop
different solutions, shared evidence must be checked against the
recipient's current state and incorporated into its subsequent plan.

\paragraph{Memory and context management.}
Retrieval-augmented generation and LongMem extend model context through
external passages and stored representations of past inputs
\citep{lewis2020rag,wang2023longmem}. MemGPT manages information across
memory tiers \citep{packer2024memgpt}; ReadAgent and Context-Folding
reduce context demands through gist memories and summaries of
completed work \citep{lee2024readagent,sun2025contextfolding}.
Mem0 and A-Mem further support memory consolidation and updates
\citep{chhikara2025mem0,xu2025amem}. Yet retaining information does not
guarantee its effective use, particularly in long contexts
\citep{liu2024lost}. In concurrent execution, relevance is also
recipient-dependent: evidence that supports one branch may be outdated
or inapplicable to another. GateTree therefore combines record lifecycle
management with branch-specific eligibility checks and selective
delivery, allowing shared information to track evolving execution states.
RCR-Router studies role-, stage-, and budget-aware routing over structured
memory with iterative updates \citep{liu2025rcr}. GateAgent focuses on the
additional distinction between a record's lifecycle status and its applicability
to a recipient's evolving candidate, coupling this decision to plan revision.

\paragraph{Planning with execution feedback.}
ReAct integrates reasoning with actions and observations
\citep{yao2023react}, while Reflexion uses feedback-derived reflections
to improve subsequent attempts \citep{shinn2023reflexion}.
SWE-agent and OpenHands support interactive execution through
agent--computer interfaces and development environments
\citep{yang2024sweagent,wang2025openhands}. AFlow uses execution feedback to
search over agent workflows \citep{zhang2025aflow}. In fact verification,
planners can adapt retrieval and conflict resolution while keeping the
claim fixed \citep{han2027dyverif}. GateTree focuses on online planning
across concurrent solution paths. Its planner combines local execution
outcomes with applicable peer evidence to revise branch objectives
and verification targets. Revised plans in turn guide context delivery,
so evidence selection and planning respond to one another throughout execution.

\section{Method}
\label{sec:method}

\begin{figure}[!ht]
\centering
\includegraphics[width=0.98\linewidth]{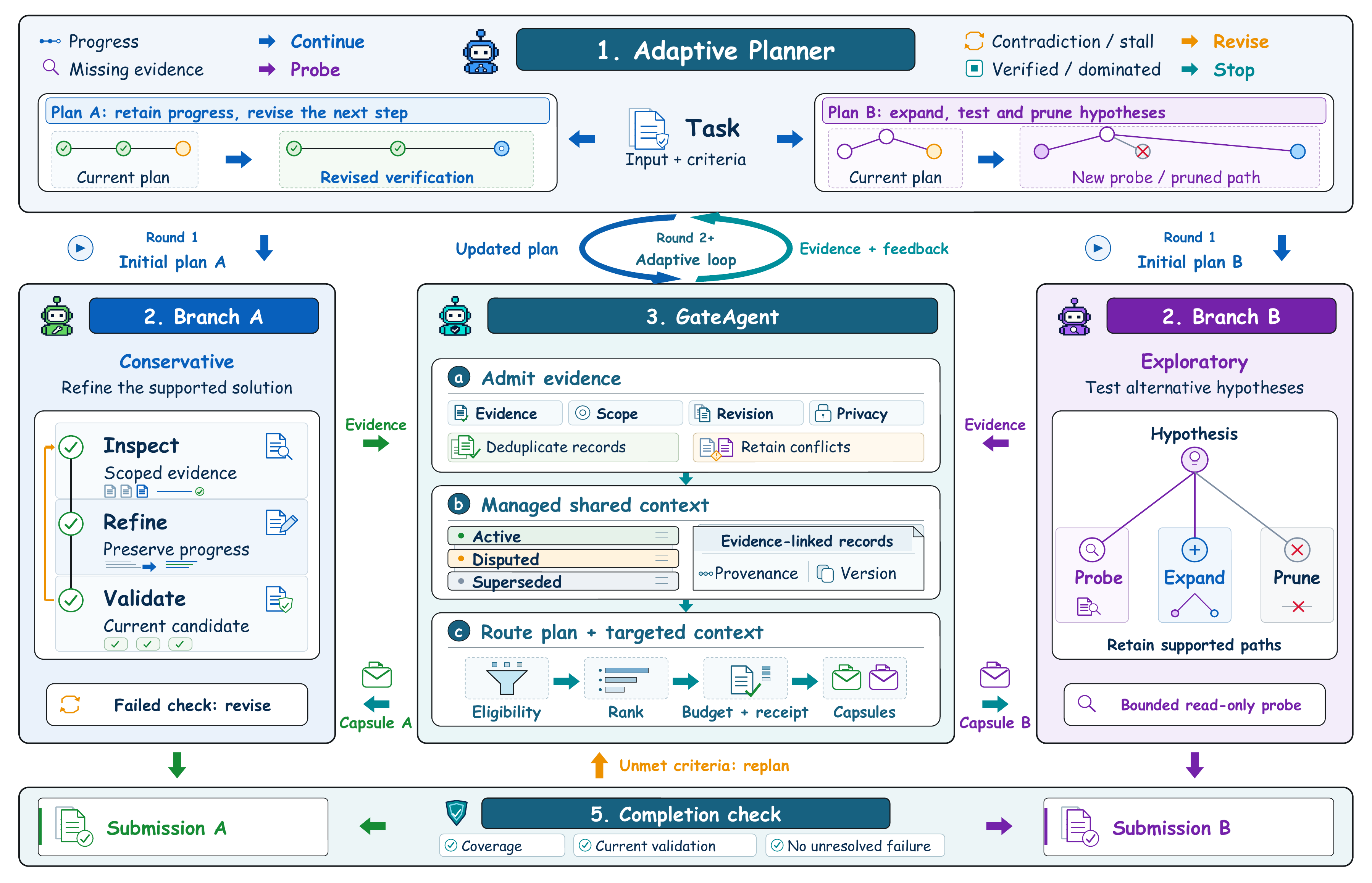}
\caption{Overview of GateTree. An adaptive Planner coordinates two concurrent branches with complementary conservative and exploratory strategies. Initial plans are dispatched directly to the workers. In subsequent coordination cycles, GateAgent checks the provenance and applicability of shared records, maintains their lifecycle states, and delivers recipient-specific context. Review capsules and local execution feedback guide plan revision, while updated plans inform context selection for continued worker execution. Each branch maintains its own candidate solution and submits separately after completion checks.}

\label{fig:overview}
\end{figure}

\subsection{Private branches and shared context}

GateTree maintains two concurrent branches: a conservative branch refines
the best-supported candidate, while an exploratory branch investigates
alternatives. Each has its own worker, private history, plan, candidate,
and submission. As these candidates evolve, a finding useful to one branch
may no longer apply to another. A task-local, LLM-based GateAgent manages
which shared records should inform each branch's next decision.

Let $S_t^b$ and $P_t^b$ denote the state and plan of branch $b\in\{A,B\}$
at coordination event $t$, and $\mathcal M_t$ the managed context.
A plan specifies an objective, assumptions, actions, expected evidence,
and verification requirements. Workers return local outcomes and proposed
shared records, whose admission and delivery GateAgent controls.

Without initial shared evidence, the Planner dispatches directly to workers.
After a branch returns an outcome, GateAgent consolidates available records
into a review capsule for the Planner. The Planner revises the branch plan
using this capsule and its local
outcome; GateAgent then delivers the updated plan and a tailored execution
capsule to the worker. Branches proceed asynchronously, with worker context
refreshed as evidence arrives. This cycle couples two decisions: which shared findings still apply, and
how the branch should proceed given those findings. Evidence sources and
completion checks vary by task; Appendix~\ref{app:implementation} describes
their instantiation for software repair and tool-free reasoning.

\subsection{Record lifecycle and applicability}

A record contains its type, content, evidence, scope, branch provenance,
version, status, and repository revision when applicable. Types distinguish
facts, observations, attempted approaches, failures, claims, and candidate
progress. These fields tie evidence to its conditions of use: a test result refers
to the candidate at revision $r$, and a derived conclusion depends on its
stated premises. Reuse requires checking those conditions against the
recipient's current state.

Deterministic admission checks validate format, require evidence references
for designated record types, reject recognized private-evaluation records and obsolete
versions, and remove exact duplicates. GateAgent then reconciles records
within their declared scope. Conflicting claims are marked disputed, while
an accepted replacement supersedes its predecessor. Both remain in the
record history but are excluded from ordinary delivery. This distinction
separates unresolved disagreement from an update that replaces earlier
information.  Before delivery, active records must satisfy type, role, phase, and cross-branch safety constraints. Supporting
evidence must match the record's declared scope, and shared claims retain
their provenance. A change to the recipient's candidate can make a record
inapplicable without superseding it for other recipients.

\subsection{Recipient-specific delivery}

For a recipient with role $a$, phase $p$, branch $b$, and revision $r$,
GateAgent constructs an eligible record set $\mathcal E_t(a,p,b,r)$.
Delivery receipts suppress previously delivered records, with a limited
repeat allowance for high-signal evidence. Delivery history and record
validity are tracked separately.

GateAgent ranks eligible records and packs them into a context capsule:
\[
K_t^{a,b}
=
\operatorname{Pack}_{W_t^{a,b}}
\bigl(\operatorname{Rank}(\mathcal E_t(a,p,b,r))\bigr),
\qquad
\widehat{\operatorname{tok}}(K_t^{a,b}) \le W_t^{a,b},
\]
where $W_t^{a,b}$ is the delivery budget and
$\widehat{\operatorname{tok}}$ is the configured token counter.
This budget covers delivered record text; the worker's full prompt
and private history are accounted for separately.

Selection reflects the current task, recipient role, execution phase,
and branch plan. The Planner receives evidence for reviewing progress
and unresolved requirements, while the worker receives evidence relevant
to executing the updated plan. GateAgent uses LLM-based selection to choose
records that support these decisions within the delivery budget. Lifecycle
management tracks which records remain active; plan-conditioned selection
turns this shared state into evidence for the next branch decision. The
selection interface and fallback rules are specified in
Appendix~\ref{app:role-instructions}.

\subsection{Feedback-driven branch planning}

After the initial dispatch, the Planner updates each branch plan using
a fresh review capsule and the latest local outcome $z_t^b$:
\[
P_{t+1}^b
=
\operatorname{Update}
\bigl(P_t^b,K_t^{\mathrm{planner},b},z_t^b\bigr).
\]
The outcome summarizes execution status, new evidence, validation results,
and unresolved requirements. The review capsule supplies applicable peer
findings alongside evidence of remaining problems. Together, they allow the
Planner to retain supported progress while redirecting work toward an
unresolved assumption or check. The revised plan then determines which
records GateAgent selects for the worker, closing the loop between shared
evidence and branch execution.

A branch-local regulator checks critical assumptions before execution.
Unsupported premises require revision, further derivation, or a bounded
read-only probe when tools are available.
Separate plan histories prevent a rejected hypothesis from automatically
invalidating the peer's plan. After an incomplete result, the Planner revises
objectives, assumptions, actions, or verification targets while retaining
supported progress. Conservative execution refines the candidate or its
checks; exploratory execution expands promising alternatives and stops
contradicted or dominated directions. These decisions use recorded progress,
candidate validity, and remaining requirements to guide continued execution.

Submission checks deliverable validity, requirement coverage, and outstanding
verification obligations using the feedback available in the task.
Branches submit their own candidates after the task-specific completion
procedure; the held-out evaluator determines final success.
Algorithm~\ref{alg:gatetree} summarizes the cycle, with implementation
details in Appendix~\ref{app:implementation}.

\section{Experiments}
\label{sec:setup}

\subsection{Evaluation settings}

\paragraph{Benchmarks.}
We evaluate GateTree on three benchmarks spanning software engineering,
expert-level reasoning, and dynamic agent interaction: SWE-bench Pro's
731 public repository-level issue-resolution tasks
\citep{deng2025swebenchpro}, HLE's 2,158 text-only questions evaluated
without tools \citep{phan2025hle}, and GAIA2's 800 scenarios, with
160 scenarios each for ambiguity, adaptability, execution, search,
and time \citep{froger2026gaia2}.

\paragraph{Baselines.}
We compare five baselines. ReAct interleaves reasoning and action
\citep{yao2023react}, OpenClaw (2026.8.1) provides a general-purpose agent
framework \citep{openclaw2026}, and mini-SWE-agent v2 (2026.8.1) is a
lightweight software-engineering scaffold \citep{yang2024sweagent}.
DeLM and AgentFugue are the closest shared-context baselines.
DeLM combines verified progress with task-queue coordination
\citep{mao2026delm}. AgentFugue supports selective access to peer
reasoning through a shared hub \citep{hu2026agentfugue}, and we replace
its original trained hub model with the evaluation backbone while
retaining the remaining framework settings.

\paragraph{Models and implementation.}
We use GLM-5.2 and DeepSeek-V4-Pro-0813 (DeepSeek), deployed on eight
NVIDIA H20 GPUs. All frameworks use temperature $1.0$, top-$p$ $1.0$,
a 32K-token generation limit per call, a 400K-token context window,
and maximum thinking effort. For the main comparison, we report means and
standard deviations over three repeated evaluations, each with two submissions per task. Pass@2
measures success in at least one submission, and Avg.\ measures the mean
success rate across the two submissions. Cost is mean inference cost per
task, with token usage converted to USD using the fixed rates in
Appendix~\ref{app:token-cost}.

\paragraph{Framework budgets.}
DeLM's original SWE-bench Verified configuration allows up to
50 agent--environment steps and six internal attempts
\citep{mao2026delm}. To accommodate the more demanding tasks in
SWE-bench Pro, we increase these limits to 75 steps and eight internal
attempts and apply the same limits across the compared frameworks.
Each framework produces two submitted attempts per task.
ReAct, OpenClaw, and mini-SWE-agent generate independent trajectories;
DeLM runs two concurrent solvers, matching GateTree's two execution
branches. AgentFugue likewise produces two submissions, with internal
peer teams that vary by benchmark. This setup aligns submission and
execution budgets while preserving each framework's coordination
mechanism. We also analyze branch scalability and role complementarity
in Appendix~\ref{app:branch-scalability}, comparing GateTree
with two, four, and eight parallel branches against one to
eight independent attempts.

\subsection{Main results}
\label{sec:results}

\begin{table}[!htbp]
\caption{Performance and inference cost across three benchmarks and two
backbone models. Results are reported as mean $\pm$ standard deviation
over three repeated evaluations. Pass@2 and Avg.\ are percentages;
Cost is the mean inference cost per task in USD. Overall reports
equally weighted means across the benchmarks.
Bold and underline indicate the best and second-best means, respectively.}
\label{tab:main}
\centering
\fontsize{8.5}{9}\selectfont
\renewcommand{\meanstd}[2]{#1{\fontsize{6.4}{8}\selectfont\kern.45pt\textpm\kern.35pt#2}}
\setlength{\tabcolsep}{0pt}
\renewcommand{\arraystretch}{1.16}
\begin{tabular}{@{}>{\raggedright\arraybackslash}p{.131\linewidth}*{3}{>{\centering\arraybackslash}p{.083\linewidth}>{\centering\arraybackslash}p{.083\linewidth}>{\centering\arraybackslash}p{.074\linewidth}}*{2}{>{\centering\arraybackslash}p{.052\linewidth}}>{\centering\arraybackslash}p{.045\linewidth}@{}}
\toprule
 & \multicolumn{3}{c}{SWE-bench Pro} & \multicolumn{3}{c}{HLE text-only} & \multicolumn{3}{c}{GAIA2} & \multicolumn{3}{c}{Overall}\\
\cmidrule(lr){2-4}\cmidrule(lr){5-7}\cmidrule(lr){8-10}\cmidrule(lr){11-13}
Method & $P@2$ & Avg. & Cost & $P@2$ & Avg. & Cost & $P@2$ & Avg. & Cost & $P@2$ & Avg. & Cost\\\midrule
\multicolumn{13}{l}{\textbf{GLM-5.2}}\\
ReAct & \meanstd{30.46}{1.14} & \meanstd{22.09}{0.87} & \meanstd{\underline{1.18}}{0.06} & \meanstd{39.36}{0.94} & \meanstd{32.87}{0.79} & \meanstd{\textbf{0.34}}{0.02} & \meanstd{41.25}{1.19} & \meanstd{35.60}{1.03} & \meanstd{\underline{0.78}}{0.04} & 37.02 & 30.19 & \textbf{0.77}\\
OpenClaw & \meanstd{31.87}{1.23} & \meanstd{27.93}{1.02} & \meanstd{1.76}{0.09} & \meanstd{43.57}{1.03} & \meanstd{36.74}{0.86} & \meanstd{0.47}{0.03} & \meanstd{43.83}{1.26} & \meanstd{39.69}{1.09} & \meanstd{0.83}{0.05} & 39.76 & 34.79 & 1.02\\
mini-SWE-agent & \meanstd{\underline{57.73}}{0.96} & \meanstd{\textbf{50.50}}{0.91} & \meanstd{2.37}{0.13} & --- & --- & --- & --- & --- & --- & --- & --- & ---\\
DeLM & \meanstd{53.67}{1.16} & \meanstd{49.86}{1.04} & \meanstd{1.81}{0.08} & \meanstd{49.63}{1.08} & \meanstd{\textbf{44.72}}{0.93} & \meanstd{\underline{0.35}}{0.02} & \meanstd{51.67}{1.32} & \meanstd{40.96}{1.14} & \meanstd{0.81}{0.04} & 51.66 & 45.18 & 0.99\\
AgentFugue & \meanstd{50.75}{1.30} & \meanstd{45.62}{1.10} & \meanstd{\textbf{1.07}}{0.05} & \meanstd{\underline{51.48}}{0.97} & \meanstd{\underline{44.61}}{0.89} & \meanstd{0.71}{0.04} & \meanstd{\underline{55.79}}{1.16} & \meanstd{\textbf{45.71}}{1.02} & \meanstd{0.79}{0.04} & \underline{52.67} & \underline{45.31} & \underline{0.86}\\
\rowcolor{gatetreeblue}
GateTree (ours) & \meanstd{\textbf{59.19}}{0.93} & \meanstd{\underline{50.21}}{0.94} & \meanstd{1.19}{0.05} & \meanstd{\textbf{57.09}}{0.83} & \meanstd{44.20}{0.87} & \meanstd{0.38}{0.02} & \meanstd{\textbf{57.13}}{0.98} & \meanstd{\underline{44.00}}{1.06} & \meanstd{\textbf{0.73}}{0.03} & \textbf{57.80} & \textbf{46.14} & \textbf{0.77}\\
\midrule
\multicolumn{13}{l}{\textbf{DeepSeek-V4-Pro-0813}}\\
ReAct & \meanstd{31.87}{1.12} & \meanstd{24.17}{0.93} & \meanstd{\textbf{0.42}}{0.02} & \meanstd{47.07}{0.92} & \meanstd{37.98}{0.81} & \meanstd{\textbf{0.08}}{0.01} & \meanstd{40.17}{1.21} & \meanstd{29.98}{1.03} & \meanstd{0.45}{0.03} & 39.70 & 30.71 & \underline{0.32}\\
OpenClaw & \meanstd{39.95}{1.19} & \meanstd{31.24}{1.06} & \meanstd{0.82}{0.04} & \meanstd{48.18}{1.02} & \meanstd{42.73}{0.87} & \meanstd{0.15}{0.01} & \meanstd{40.92}{1.23} & \meanstd{30.85}{1.07} & \meanstd{0.54}{0.03} & 43.02 & 34.94 & 0.50\\
mini-SWE-agent & \meanstd{\textbf{61.24}}{0.97} & \meanstd{\textbf{53.51}}{0.94} & \meanstd{0.76}{0.04} & --- & --- & --- & --- & --- & --- & --- & --- & ---\\
DeLM & \meanstd{54.08}{1.14} & \meanstd{44.51}{1.01} & \meanstd{0.65}{0.03} & \meanstd{55.64}{1.04} & \meanstd{52.80}{0.92} & \meanstd{0.18}{0.01} & \meanstd{\underline{47.21}}{1.18} & \meanstd{\textbf{43.21}}{1.01} & \meanstd{0.49}{0.03} & \underline{52.31} & \textbf{46.84} & 0.44\\
AgentFugue & \meanstd{54.40}{1.23} & \meanstd{43.91}{1.07} & \meanstd{0.48}{0.03} & \meanstd{\underline{56.53}}{0.99} & \meanstd{\underline{52.91}}{0.86} & \meanstd{0.12}{0.01} & \meanstd{43.17}{1.28} & \meanstd{\underline{40.75}}{1.09} & \meanstd{\textbf{0.39}}{0.02} & 51.37 & 45.86 & 0.33\\
\rowcolor{gatetreeblue}
GateTree (ours) & \meanstd{\underline{60.28}}{0.89} & \meanstd{\underline{46.01}}{0.98} & \meanstd{\underline{0.44}}{0.02} & \meanstd{\textbf{60.09}}{0.84} & \meanstd{\textbf{53.10}}{0.91} & \meanstd{\underline{0.10}}{0.01} & \meanstd{\textbf{51.63}}{0.98} & \meanstd{40.60}{1.03} & \meanstd{\underline{0.40}}{0.02} & \textbf{57.33} & \underline{46.57} & \textbf{0.31}\\
\bottomrule
\end{tabular}
\end{table}

Table~\ref{tab:main} shows that GateTree combines broad task coverage
with efficient inference across software engineering, reasoning, and
dynamic interaction. GateTree leads Overall Pass@2 under both backbones,
with lower cost than the strongest Pass@2 baseline in each setting and
an average reduction of 30.17\%. It ranks first in Overall Avg. with
GLM-5.2 and second with DeepSeek, reaching 46.14\% and 46.57\%, respectively.
On SWE-bench Pro, GateTree exceeds mini-SWE-agent by 1.46 Pass@2 points
with GLM-5.2 at 49.79\% lower cost. With DeepSeek, it achieves 60.28\%
compared with mini-SWE-agent's 61.24\%, while reducing cost by 42.11\%.
Its shared coordination framework also supports tool-free reasoning and
dynamic interaction, extending beyond the software-engineering evaluation
of mini-SWE-agent.
GateTree also exceeds both shared-context baselines, DeLM and AgentFugue,
in Pass@2 and ranks second in Avg. under both backbones. These results
show strong repair coverage at substantially lower inference cost than
the leading software-engineering scaffold.

The coverage gains are larger on text-only HLE, where GateTree improves
over AgentFugue by 5.61 and 3.56 percentage points while lowering cost.
With DeepSeek, it also achieves the highest Avg. at 53.10\%.
GateAgent manages evolving derivations and critiques, allowing branches
to revise their reasoning using applicable peer evidence. These gains
demonstrate effective shared-context coordination in a tool-free setting,
extending the framework beyond executable feedback. On GAIA2, GateTree
leads Pass@2 under both backbones at lower cost than the strongest
Pass@2 baseline, extending its coverage--cost advantage to dynamic
interaction. The following ablations examine how context management
and adaptive planning contribute to these gains, both individually
and through their interaction. On GAIA2--DeepSeek, GateTree has higher
Pass@2 than DeLM (51.63\% vs.\ 47.21\%) but lower Avg.\ (40.60\% vs.\
43.21\%), distinguishing broader coverage from average submission quality.
The context study below further examines when selective delivery helps.

\FloatBarrier
\widowpenalty=150
\setstretch{1.045}
\section{Analysis}
\label{sec:context-analysis}
\subsection{Component ablation}
\label{sec:component-ablation}

\begin{figure}[!htb]
\centering
\includegraphics[width=.88\linewidth]{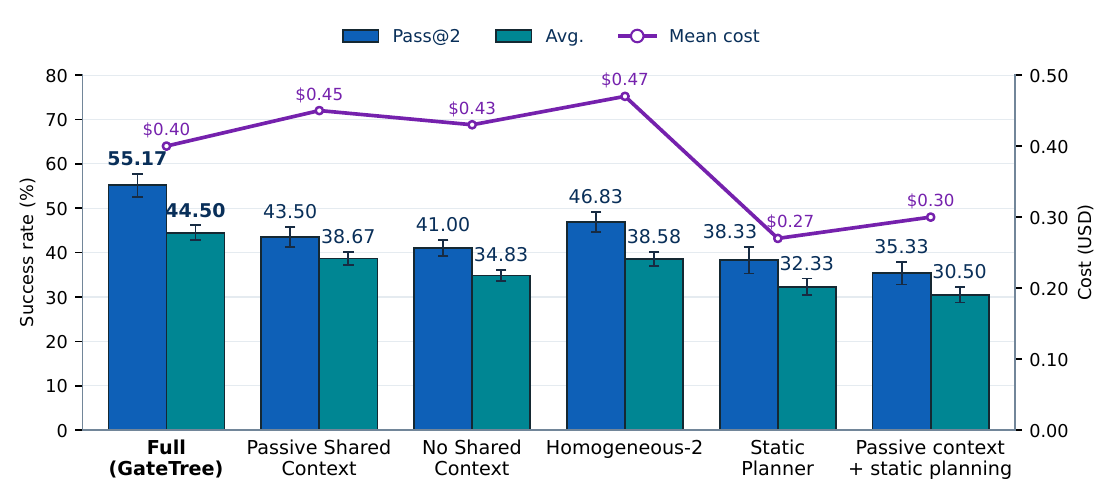}
\caption{Component ablation. Bars show the three-run mean \(\pm\) sample SD for Pass@2 and Avg.; the line shows mean cost per task.}
\label{fig:component-ablation}
\end{figure}

We repeat each component ablation three times on the same 200 SWE-bench Pro
tasks with DeepSeek. Table~\ref{tab:extended-ablation} reports mean and
sample standard deviation. Full GateTree achieves
\(55.17 \pm 2.57\)\% Pass@2 and \(44.50 \pm 1.64\)\% Avg. Passive Shared Context replaces GateAgent with an append-only
chronological board, jointly removing admission checks, recipient-specific
routing, deduplication, and priority selection. No Shared Context disables
cross-branch delivery; Homogeneous-2 gives both workers the same profile;
and Static Planner executes the initial plans without replanning. Combining
passive sharing with static planning completes a $2\times2$ comparison.

Across the three runs, passive sharing improves over independent branches.
Managed context adds another 11.67 Pass@2 points. In Run 1 it also
reduces mean cost from \$0.45 to \$0.40. The success gain reflects the
combined contribution of admission, selection, and delivery to reuse of
shared progress. Differentiated branches outperform homogeneous workers
by 8.33 points, supporting the combination of conservative and exploratory
strategies. Removing replanning causes the largest single-component
decline. The factorial comparison shows that adaptive planning improves
mean Pass@2 by 16.83 points with GateAgent and 8.17 points with passive
sharing. The resulting 8.67-point interaction supports complementarity
between evidence management and replanning
(Appendix~\ref{app:factorial-ablation}).

\subsection{Context management effectiveness}

Effective sharing requires selecting evidence that supports the
recipient's next decision. We examine this capability through two
studies: a comparison of context-selection policies and a controlled
analysis of source length and evidence density. Both follow the
component ablation's task subset, backbone, and evaluation settings.

\paragraph{Dynamic context selection.}
We compare GateAgent with four alternatives. Recent selects the newest
records; Priority ranks patch progress, failures, observations, and facts
in a fixed order. Plan-aware retrieval uses Sentence-BERT
embeddings and Milvus cosine search with the same adaptive Planner.
These policies use a 2K-token delivery budget, excluding private context.
All Context delivers all eligible records without this cap.
Appendix~\ref{app:semantic-pilot} details the retrieval baseline.

\begin{table}[!htb]
\caption{Context-policy comparison. Cost is mean total inference cost per task in USD.}
\label{tab:context-selection}
\centering
\fontsize{10}{11.6615}\selectfont
\setlength{\tabcolsep}{5pt}
\renewcommand{\arraystretch}{1.12}
\begin{tabular}{L{.30}L{.14}R{.145}R{.16}R{.13}R{.125}}
\toprule
Method & Budget & Pass@2 & Attempts & Steps & Cost \\
\midrule
Recent & 2K & 44.50\% & 6.32 & 52.32 & 0.48 \\
Priority & 2K & 49.50\% & 6.11 & 51.66 & 0.45 \\
Sentence-BERT retrieval & 2K & 51.50\% & 6.03 & 50.21 & \textbf{0.37} \\
\rowcolor{gatetreeblue}
GateAgent & 2K & \textbf{54.50\%} & \textbf{5.88} &
\textbf{48.84} & 0.40 \\
All Context & Unlimited & 49.00\% & 6.70 & 56.46 & 0.67 \\
\bottomrule
\end{tabular}
\end{table}

GateAgent achieves the highest Pass@2 (Table~\ref{tab:context-selection}).
It exceeds plan-aware retrieval by 3.00 points (109 vs.\ 103 solved tasks)
and 1.50 Avg.\ points (44.25\% vs.\ 42.75\%), at USD~0.03 additional
cost per task. Retrieval recovers much of the gain over passive sharing;
full governance adds a further benefit. GateAgent also exceeds Recent,
Priority, and All Context by 10.00, 5.00, and 5.50 points, respectively,
with fewer attempts and steps and lower cost than these three policies.

\paragraph{Robustness to distracting context.}
\label{sec:context-routing}
We vary source length and evidence density to identify when selective
delivery helps. Direct Read receives the full source each round;
GateAgent selects a 2K--16K-token capsule. Relevant content comprises
target-task repository observations before the first edit, including file
reads, searches, and call-relationship outputs. Distractors contain the
same observation types from other tasks, preferentially in the same
repository, and can share symbols, structures, and terminology with the target.
Relevance is defined by task provenance. Both methods receive identical
sources across twelve conditions: source lengths
$L\in\{8\mathrm{K},32\mathrm{K},96\mathrm{K}\}$ and relevant-content fractions
$D\in\{5\%,10\%,20\%,50\%\}$, measured with the DeepSeek tokenizer.
For example, the 32K, 20\% source contains 32,768 tokens: 6,554 target-task
tokens and 26,214 distractor tokens. Post-edit repair results are excluded.
Appendix~\ref{app:context-construction} details construction.

\begin{figure}[!ht]
\centering
\includegraphics[width=0.93\linewidth]{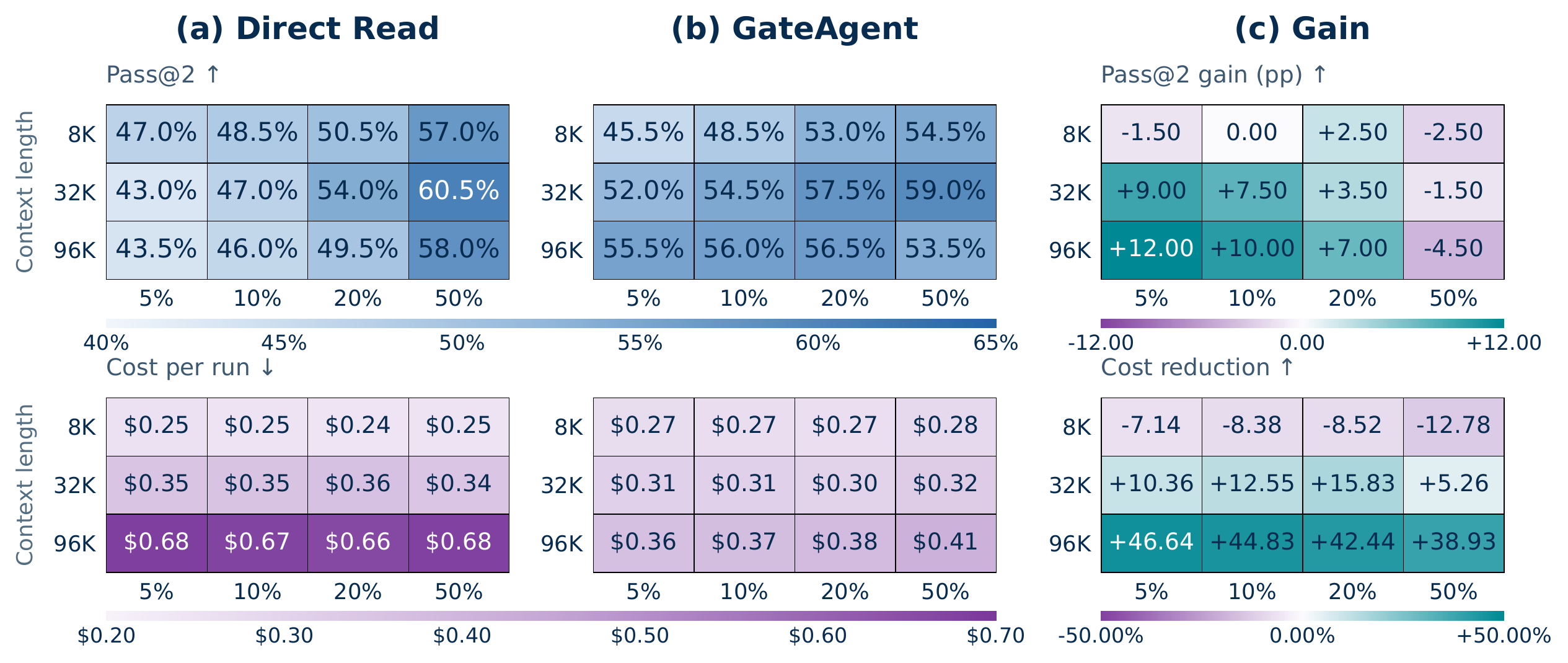}
\caption{Selective delivery improves the success--cost trade-off most in long contexts with sparse relevant evidence. Gain reports the Pass@2 difference in percentage points and relative cost reduction against Direct Read; positive values favor GateAgent.}
\label{fig:context-routing-grid}
\end{figure}

GateAgent's advantage grows as the source context becomes longer
and relevant evidence more dispersed
(Figure~\ref{fig:context-routing-grid}). At 32K, it improves
macro-average Pass@2 by 4.63 points while reducing cost by 11.07\%;
at 96K, these gains reach 6.13 points and 43.22\%, respectively.
The largest accuracy improvement occurs at 96K and 5\% density,
where GateAgent achieves 55.50\% Pass@2 compared with 43.50\%
for Direct Read. Across densities of 5\%--20\%, selective delivery
becomes increasingly effective as shared history grows, concentrating
worker context on evidence from the target task.

Source density determines the trade-off between selective and full-context
delivery. GateAgent provides its strongest success--cost gains for long,
sparse histories. Direct Read is more accurate at 50\% density across
all lengths, while GateAgent remains cheaper at 32K and 96K; at 8K,
selection adds cost without an aggregate accuracy gain. These results
identify when selection is most useful and when preserving more of the
available evidence improves accuracy.

\subsection{Branch scalability and role complementarity}
\label{sec:branch-scalability}

We examine whether shared collaboration improves on independent attempts
and how its benefits scale with branch count. The experiment uses the
same 200 SWE-bench Pro tasks and DeepSeek backbone as the component study.
GateTree maintains equal numbers of conservative (C) and exploratory (E)
branches. Independent baselines repeat each role without sharing information.
Comparisons match branch or attempt counts and per-branch budgets; total
available budget scales with count, and actual token use is reported separately.
Figure~\ref{fig:branch-scalability} summarizes the results, with complete
per-attempt statistics in Appendix~\ref{app:branch-scalability}.

\begin{table}[!htbp]
\caption{Matched-count comparison on 200 SWE-bench Pro tasks. Coverage is
in percent; tokens are mean totals per task in millions. C and E denote
independent conservative and exploratory attempts.}
\label{tab:branch-summary}
\centering\fontsize{10}{11}\selectfont
\setlength{\tabcolsep}{6pt}
\renewcommand{\arraystretch}{1.12}
\begin{tabular*}{\linewidth}{@{\extracolsep{\fill}}crrrrr@{}}
\toprule
\multirow{2}{*}{$N$} & \multicolumn{3}{c}{Coverage (\%) $\uparrow$} & \multicolumn{2}{c}{Tokens (M) $\downarrow$} \\
\cmidrule(lr){2-4}\cmidrule(l){5-6}
 & Independent C & Independent E & GateTree & Independent E & GateTree \\
\midrule
2 & 45.50 & 50.50 & \cellcolor{gatetreeblue}\textbf{54.50} & 1.134 & \multicolumn{1}{>{\columncolor{gatetreeblue}[6pt][0pt]}r@{}}{\textbf{0.828}} \\
4 & 51.50 & 55.50 & \cellcolor{gatetreeblue}\textbf{59.00} & 2.199 & \multicolumn{1}{>{\columncolor{gatetreeblue}[6pt][0pt]}r@{}}{\textbf{1.658}} \\
8 & 59.50 & 61.00 & \cellcolor{gatetreeblue}\textbf{62.50} & 4.368 & \multicolumn{1}{>{\columncolor{gatetreeblue}[6pt][0pt]}r@{}}{\textbf{3.309}} \\
\bottomrule
\end{tabular*}
\end{table}

\begin{figure}[!htbp]
\centering
\includegraphics[width=\linewidth]{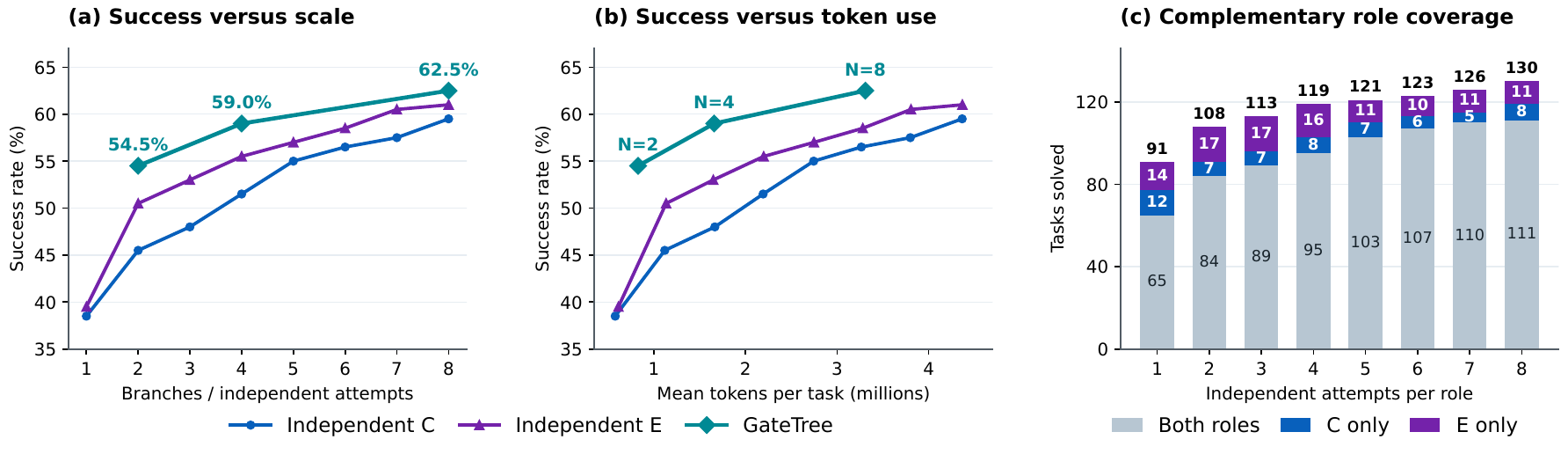}
\caption{Scaling shared branches and independent attempts on 200 SWE-bench
Pro tasks with DeepSeek. (a) Success at matched branch or attempt counts.
(b) Success versus mean token use per task. (c) Overlap between tasks solved
by the first $k$ conservative attempts and the first $k$ exploratory attempts;
bar totals are their union and therefore involve $2k$ independent attempts.}
\label{fig:branch-scalability}
\end{figure}

\paragraph{Coverage and token efficiency.}
GateTree solves 109, 118, and 125 tasks with two, four, and eight branches,
respectively. It exceeds the stronger independent exploratory baseline by
4.00, 3.50, and 1.50 percentage points, while using 26.98\%, 24.60\%, and
24.24\% fewer tokens (Table~\ref{tab:branch-summary}). Thus, shared execution
improves the coverage--token trade-off at all three matched scales.
Coverage increases from 54.50\% to 59.00\% and 62.50\%, with progressively
smaller gains as branches are added.

\paragraph{Complementary roles.}
Independent exploratory attempts solve more tasks overall, but conservative
attempts contribute exclusive successes at every scale. A single C attempt
solves 77 tasks and a single E attempt solves 79; they share 65 successes,
with 12 C-only and 14 E-only successes. Together, these two independent
attempts cover 91 tasks (45.50\%) using 1.191 million tokens, compared with
109 tasks (54.50\%) and 0.828 million tokens for two-branch GateTree.
With eight attempts per role, the union reaches 130 tasks, including eight
C-only and eleven E-only successes, across sixteen total attempts.
The overlap in Figure~\ref{fig:branch-scalability}(c) therefore measures
complementarity across $2k$ attempts, separately from the matched-count
comparisons in panels (a) and (b).

A separate sharing-toggle experiment holds the total token-budget settings
fixed and measures each branch's success and exclusive coverage. Sharing
increases conservative success from 30.00\% to 39.00\% and exploratory
success from 39.00\% to 49.50\%; Avg.\ rises by 9.75 points and Pass@2 by
14.00 points. Appendix~\ref{app:branch-scalability} reports these results
separately from the independent-attempt series. Together, the analyses
show gains in individual quality alongside broader collaborative coverage.

\subsection{Failure modes and trajectory analysis}
\label{sec:failure-modes}
\label{sec:trajectory-analysis}

Figure~\ref{fig:motivation} summarizes four non-exclusive problem categories
across 1,200 two-branch runs on 200 SWE-bench Pro tasks, two models, and
three frameworks. Appendix~\ref{app:failure-cases} provides definitions, independent reannotation,
and a critical-evidence omission audit. GateTree has the lowest incidence
in all three coordination categories across both models and outcome groups.
Among failed DeepSeek runs, information-governance incidence is 18.2\%,
versus 43.8\% for DeLM and 61.0\% for AgentFugue; validation or termination
rates are 26.1\%, 48.2\%, and 69.5\%, respectively. GLM shows the same
pattern, and failed runs exhibit more problems in every category.

\begin{figure}[!htbp]
\centering
\includegraphics[width=.97\textwidth]{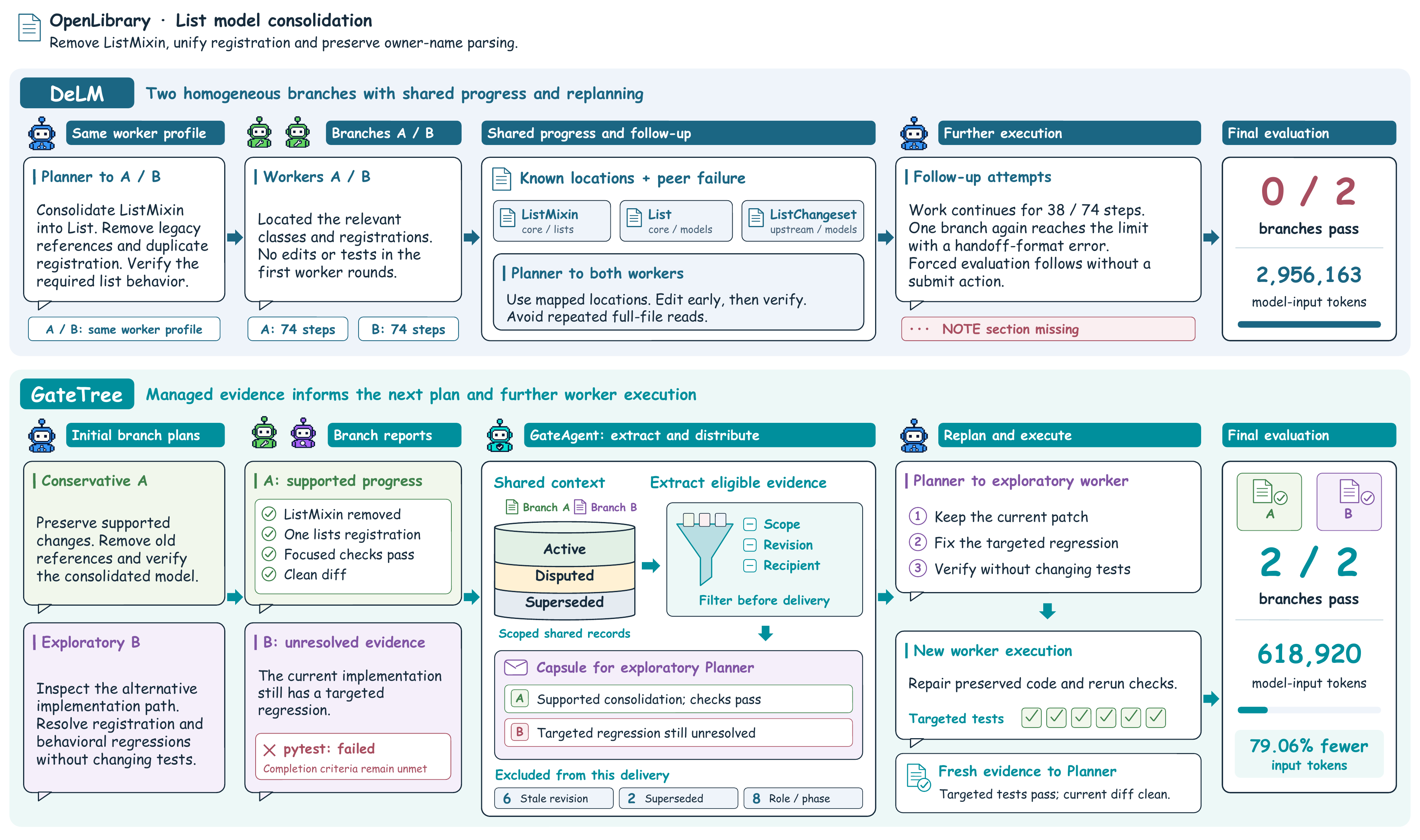}
\caption{Managed evidence guides targeted replanning in a SWE-bench Pro
case with DeepSeek. DeLM fails in both branches, whereas GateTree passes in both with fewer input tokens. Dialogue paraphrases
selected events; token counts cover cumulative model inputs over
each full run.}
\label{fig:trajectory-dialogue}
\end{figure}

Figure~\ref{fig:trajectory-dialogue} illustrates coordination on an OpenLibrary
list-model consolidation task. DeLM's workers locate relevant code but
complete neither edits nor tests. Despite instructions to edit early,
one branch reaches the step limit with a format error. Forced evaluation
proceeds without an explicit submission; neither candidate passes.

\begin{samepage}
GateTree combines the conservative branch's supported progress with the
exploratory branch's unresolved regression. GateAgent excludes stale and
inapplicable records, and the revised plan preserves the candidate while
targeting the regression and its verification. Both branches pass final
evaluation with 79.06\% fewer input tokens than DeLM, illustrating how
scoped evidence guides subsequent execution. The next execution follows a
concrete plan grounded in the two branches' current evidence.

\medskip
\end{samepage}

\section{Conclusion}
GateTree couples shared-context management with adaptive planning across
complementary branches. GateAgent selects applicable evidence to inform
plan revision, and updated plans guide subsequent delivery. Across three
benchmarks, GateTree achieves the highest benchmark-averaged Pass@2 under
both backbones, with 30.17\% lower cost on average than each setting's
strongest Pass@2 baseline. Ablations support the contributions of evidence
governance and plan-conditioned selection beyond lightweight retrieval;
controlled studies show when selective delivery is most useful. This
feedback loop ties evidence validity and selection to the recipient's
changing plan, enabling concurrent agents to reuse progress while adapting
and verifying their own solution paths.

\begingroup
\setstretch{1.0}
\fontsize{9.7}{11.8}\selectfont
\setlength{\bibsep}{3pt plus 1pt minus 1pt}
\apptocmd{\thebibliography}{\interlinepenalty=10000}{}{}
\bibliography{refs}
\endgroup
\bibliographystyle{iclr2027_conference}

\clearpage
\appendix
\etocdepthtag.toc{appendix}

\begingroup
\etocsettagdepth{main}{none}
\etocsettagdepth{appendix}{subsection}
\etocsetnexttocdepth{subsection}
\etocsettocstyle{\subsection*{Appendix contents}}{}
\tableofcontents
\endgroup

\section{Context Construction and Paired Comparisons}
\label{app:context-construction}

\begin{figure}[!ht]
\centering
\includegraphics[width=\linewidth]{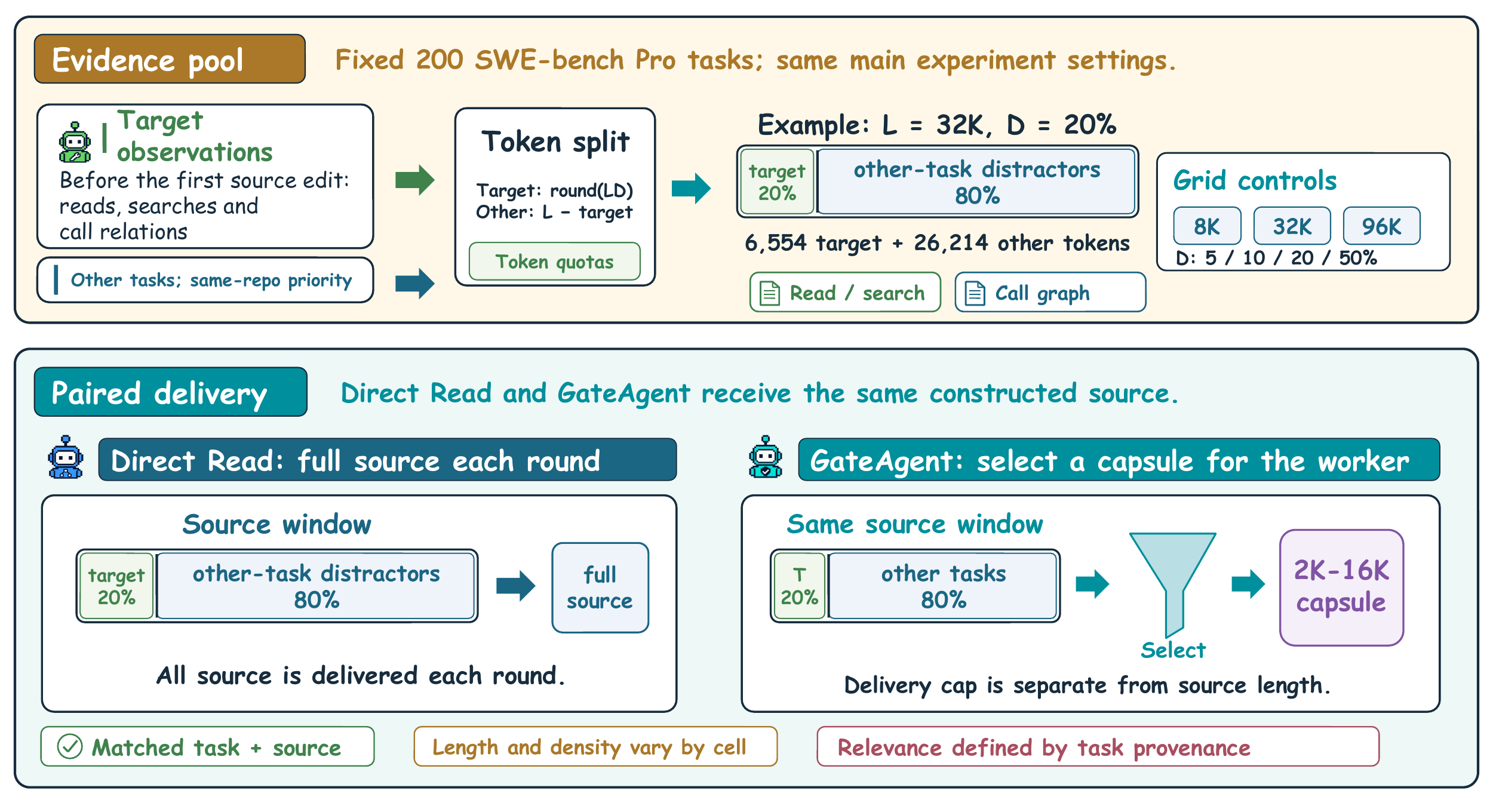}
\caption{Construction of paired context conditions. Target-task
observations before the first source edit are combined with observations
from other tasks, preferentially in the same repository. The token counts
illustrate the 32K, 20\% condition. Direct Read and GateAgent receive the
same constructed source; they differ in full-context delivery versus a
bounded, selected capsule for the Worker.}
\label{fig:appendix-context-pairing}
\end{figure}

The context study uses a fixed subset of 200 SWE-bench Pro tasks with
DeepSeek and the main experiment's inference and execution settings.
Target-task material consists of repository observations collected before
the first source-code edit: file reads, searches, and call-relation outputs.
Distractors use the same observation types from other tasks, with preference
for tasks in the same repository. Shared symbols and terminology can therefore
appear in both pools. Density measures the proportion of target-task material
by provenance; the usefulness of individual observations can vary within
both pools. Post-edit repair results are excluded from the target pool.
Figure~\ref{fig:appendix-context-pairing} shows how the pools are combined
and delivered.

For source length $L$ and target-task density $D$, we allocate tokens
between the two pools as follows:
\[
N_{\mathrm{target}}=\operatorname{round}(LD),\qquad
N_{\mathrm{other}}=L-N_{\mathrm{target}}.
\]
Tokens are counted with the DeepSeek tokenizer, with $\mathrm{K}=1024$. Thus,
a 32K source at 20\% density allocates 6,554 tokens to target-task
observations and 26,214 to distractors. The twelve conditions combine 8K,
32K, and 96K source lengths with target-task densities of 5\%, 10\%, 20\%,
and 50\%, reusing the same 200-task pool throughout. The allocation rule
sets the target count in each condition; all remaining tokens come from
other-task material.

Both context studies hold the task pool, backbone, and execution budget fixed
while varying how shared material is selected or delivered. Within each
robustness-study pair, Direct Read and GateAgent receive the same constructed
source, with length and density fixed within each pair. In the selection-policy
study, Recent, Priority, and GateAgent
share the same 2K delivery window. All Context removes this additional cap
while retaining eligibility checks. The shared-record delivery window is
accounted for separately from the model context window and total inference use.

\section{Extended Component Ablations}
\label{app:factorial-ablation}

\subsection{Context management and adaptive planning}

To examine the interaction between context management and adaptive planning,
we extend the component ablation to a $2\times2$ factorial comparison by adding passive
shared context with static planning to the three corresponding configurations in
Figure~\ref{fig:component-ablation}. The two factors are context management
(an append-only shared board or GateAgent) and planning adaptivity (fixed
initial plans or plans revised using execution feedback). All configurations
retain the conservative and exploratory branches and use the same 200
SWE-bench Pro tasks with DeepSeek, under the inference settings and resource
limits of the component ablation.

\begin{figure}[!ht]
\centering
\includegraphics[width=\linewidth]{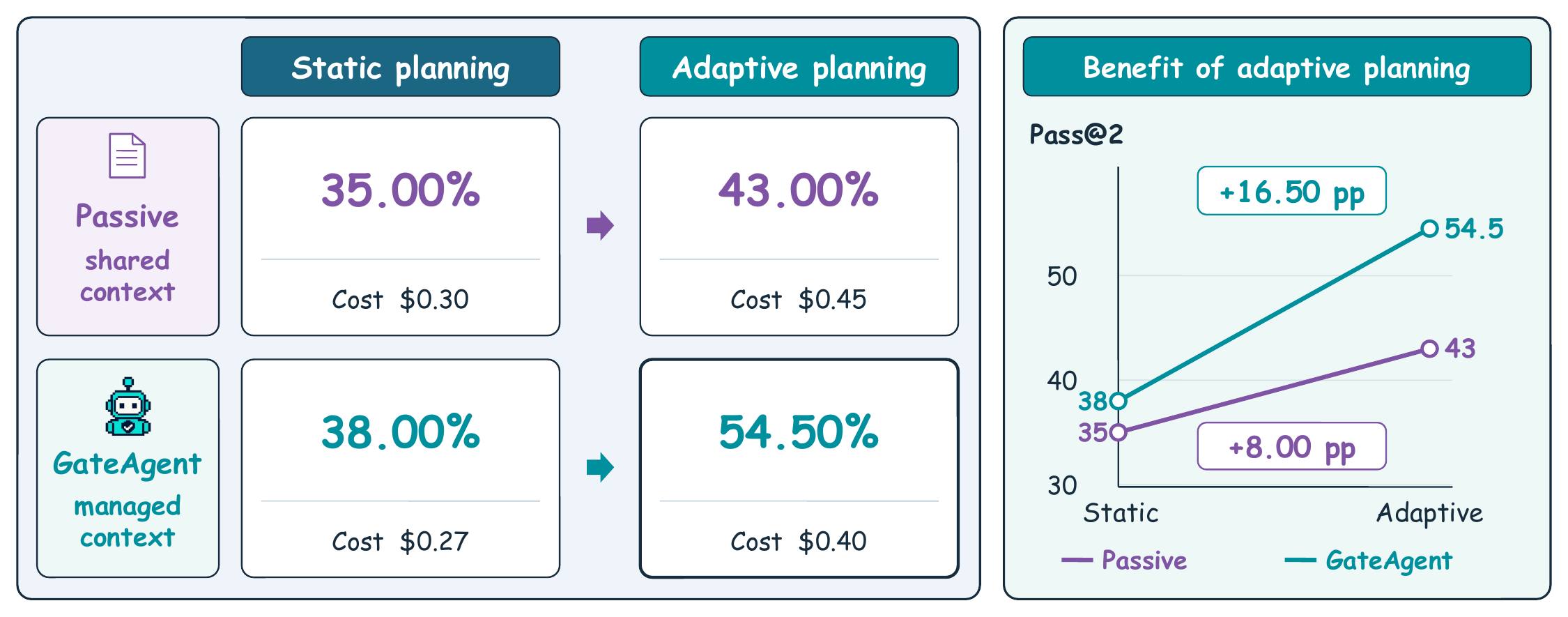}
\caption{Interaction between context management and adaptive planning
(Run 1). Left: Pass@2 and mean cost per run for the four configurations.
Right: the improvement from static to adaptive planning under each
context policy.}
\label{fig:factorial-ablation}
\end{figure}

We measure the interaction as the difference between the adaptive-planning
gain under managed context and the same gain under passive shared context:
\[
\Delta_{\mathrm{coupling}}
= \bigl(G_{\mathrm{adaptive}}-G_{\mathrm{static}}\bigr)
- \bigl(P_{\mathrm{adaptive}}-P_{\mathrm{static}}\bigr),
\]
where $G$ and $P$ denote task-level Pass@2 under GateAgent and passive sharing,
respectively. A positive value means that adaptive planning provides a larger
improvement when paired with managed context.

Across the three runs (Table~\ref{tab:extended-ablation}), mean Pass@2
increases from 35.33\% to 43.50\% under passive sharing and from 38.33\% to
55.17\% with GateAgent. The interaction is 8.67 percentage points,
computed before rounding. Figure~\ref{fig:factorial-ablation} illustrates
the same comparison for Run 1.

\subsection{Applicability filtering and plan-conditioned selection}
\label{app:extended-ablation}

We further separate two mechanisms within GateAgent: explicit applicability
checks before delivery and selection conditioned on the updated branch plan.
The study uses the same fixed 200 SWE-bench Pro task IDs and
DeepSeek-V4-Pro-0813 backbone as the component ablation, with one conservative
and one exploratory branch. Full and the three targeted variants retain the
same adaptive Planner, including its model, prompts, and update rules.
Assumption checks, current-candidate verification, requirement coverage, and
submission conditions are also held fixed. Execution follows the same
75-step and eight-internal-attempt limits and counting conventions.
Worker capsules use Table~\ref{tab:context-selection}'s 2K delivery budget,
with unchanged token accounting, truncation, and handoff priority.
Admission, record lifecycle management, deduplication, delivery receipts,
retries, and fallback behavior are retained across these four configurations.

\begin{table}[!htbp]
\caption{Extended component ablation on 200 SWE-bench Pro tasks with
DeepSeek. Pass@2 and Avg.\ are mean \(\pm\) sample SD (\%) over three runs.
Cost is the Run 1 mean inference cost per task in USD, including Planner
and GateAgent calls where present. Bold marks the best mean in each column.}
\label{tab:extended-ablation}
\centering
\fontsize{10}{11}\selectfont
\setlength{\tabcolsep}{8pt}
\renewcommand{\arraystretch}{1.12}
\begin{tabular}{L{.425}R{.19}R{.19}R{.195}}
\toprule
Configuration & Pass@2 $\uparrow$ & Avg.\ $\uparrow$ & Run 1 cost $\downarrow$ \\
\midrule
\rowcolor{gatetreeblue}
Full GateTree & \(\mathbf{55.17} \pm 2.57\) & \(\mathbf{44.50} \pm 1.64\) & 0.40 \\
w/o Applicability Filter & \(49.83 \pm 2.52\) & \(41.00 \pm 1.64\) & 0.44 \\
w/o Plan-conditioned Selection & \(51.17 \pm 2.25\) & \(42.17 \pm 1.51\) & 0.42 \\
w/o Both & \(46.67 \pm 2.02\) & \(39.33 \pm 1.51\) & 0.46 \\
\midrule
Passive Shared Context & \(43.50 \pm 2.29\) & \(38.67 \pm 1.51\) & 0.45 \\
No Shared Context & \(41.00 \pm 1.80\) & \(34.83 \pm 1.28\) & 0.43 \\
Homogeneous-2 & \(46.83 \pm 2.25\) & \(38.58 \pm 1.63\) & 0.47 \\
Static Planner & \(38.33 \pm 3.01\) & \(32.33 \pm 1.84\) & \textbf{0.27} \\
Passive + Static & \(35.33 \pm 2.52\) & \(30.50 \pm 1.75\) & 0.30 \\
\bottomrule
\end{tabular}
\end{table}

In w/o Applicability Filter, we remove delivery-time checks for recipient
role and phase, branch and artifact-revision compatibility, and revision
portability for cross-branch evidence. Records retain their provenance,
revision, and scope metadata, which remain available to the semantic
selector and Worker. Task boundaries, privacy and sharing authorization,
private-evaluation exclusion, evidence-reference requirements, active-status
checks, version management, and deduplication remain in place. This variant
isolates the contribution of explicit applicability filtering alongside
semantic selection and final verification of the current candidate.

In w/o Plan-conditioned Selection, the Planner still receives its review
capsule, revises the plan, and sends that updated plan to the Worker.
The intervention changes only the inputs used to select evidence for the
Worker execution capsule. Writing $x$ for the original task, $q$ for the
recipient information, and $\mathcal E$ for eligible records, the two
selection rules are
\[
\begin{aligned}
K_{\mathrm{full}}
&= \operatorname{Pack}_{2\mathrm{K}}
   \bigl(\operatorname{Select}(\mathcal E,x,q,P_{t+1}^{b})\bigr),\\
K_{\mathrm{no\mbox{-}plan}}
&= \operatorname{Pack}_{2\mathrm{K}}
   \bigl(\operatorname{Select}(\mathcal E,x,q)\bigr).
\end{aligned}
\]
The ablated selector receives the original task, recipient information, and
candidate evidence, with plan-derived objectives, assumptions, actions,
verification targets, and delegated task text omitted from its input.
The same exclusion applies to the TASK field, delegated-objective fields,
and candidate handoff text, preventing these inputs from reintroducing the
updated plan. No initial or earlier plan is substituted. The current plan
is still delivered to the Worker through the normal handoff path, with
unchanged priority and budget accounting; Planner review is unchanged.
This intervention tests whether evidence selection benefits from knowing
what the Worker will do next while preserving adaptive planning itself.

The w/o Both configuration applies both interventions. It retains admission,
record lifecycle management, deduplication, and semantic selection, isolating
the combined contribution of applicability filtering and plan conditioning
within the managed-context framework. The remaining rows in
Table~\ref{tab:extended-ablation} reproduce the broader component variants
for comparison.

Across the three runs, removing applicability filtering lowers mean
Pass@2 by 5.33 percentage points and mean Avg.\ by 3.50 points. Removing
plan-conditioned selection lowers them by 4.00 and 2.33 points,
respectively, while the Planner continues to revise its plans. Removing
both produces the largest declines among the targeted variants: 8.50
Pass@2 points and 5.17 Avg.\ points. Each mechanism improves mean success
with and without the other. In Run 1, Full GateTree also has the lowest
cost among these four configurations.

\subsection{Plan-aware retrieval and orchestration pilot}
\label{app:semantic-pilot}
The lightweight semantic baseline uses Sentence-BERT embeddings
\citep{reimers2019sentencebert} and Milvus for cosine-similarity
retrieval. Queries combine the original task, recipient information, execution
phase, and updated branch plan. Retrieval texts include record content,
provenance, scope, and version. The baseline uses the same 200-task
SWE-bench Pro subset, DeepSeek backbone, branch roles, adaptive Planner,
execution limits, verification procedures, and 2K-token delivery budget.
It retains deterministic admission, deduplication, and delivery-history rules,
but replaces LLM-based conflict reconciliation, lifecycle updates,
recipient-applicability judgments, and evidence selection with semantic
retrieval. Thus, the comparison evaluates the full governance mechanism,
not LLM-based ranking alone. Table~\ref{tab:context-selection} reports
Pass@2 and cost; Avg.\ is 42.75\%, versus 38.50\% for passive sharing
and 44.25\% for full GateTree. Inference cost follows Appendix~\ref{app:token-cost}.

We also evaluated AOrchestra and DeLM with and without GateAgent in an
early pilot on 50 sampled SWE-bench Pro tasks (Table~\ref{tab:ao-pilot}).
The 30/60-minute budgets comprise 20/50 minutes of framework execution
and 10 minutes for Docker-related operations. Both frameworks improve
with GateAgent. Our subsequent focus on persistent parallel collaboration
motivated the main baseline selection; DeLM also provided the stronger
pilot baseline. These time-budgeted pilot results are separate from the
200-task component study and the full benchmark comparison.

\begin{table}[!htbp]
\caption{Orchestration pilot on 50 SWE-bench Pro tasks. Values are Pass@2 (\%).}
\label{tab:ao-pilot}
\centering\fontsize{10}{11}\selectfont
\setlength{\tabcolsep}{7pt}
\begin{tabular*}{\linewidth}{@{\extracolsep{\fill}}lrrrr}
\toprule
Budget & AOrchestra & + GateAgent & DeLM & + GateAgent \\
\midrule
30 min & 14.0 & 18.0 & 24.0 & 26.0 \\
60 min & 32.0 & 40.0 & 36.0 & 44.0 \\
\bottomrule
\end{tabular*}
\end{table}

\section{Branch Scalability and Role Complementarity}
\label{app:branch-scalability}

We examine whether GateTree benefits from additional execution branches and
how shared collaboration compares with independent attempts. This study uses
the same 200-task SWE-bench Pro subset and DeepSeek backbone as the component
ablation, with comparable base execution settings and per-branch budgets.
Each branch receives the same budget, so the total available inference
budget scales with branch count. We compare success at matched branch or
attempt counts and report actual token use separately.

GateTree uses two, four, or eight shared branches, with equal numbers of
conservative and exploratory workers: $1+1$, $2+2$, and $4+4$, respectively.
GateAgent manages evidence exchange among the branches. The independent
baselines run eight attempts for each role, without sharing information
between attempts. For each role, we measure cumulative success over the
first $k$ attempts, $k=1,\ldots,8$: a task is solved if at least one attempt
succeeds. GateTree uses the same task-level criterion across its $N$ branches.
Token use is the mean per task across the corresponding branches or
attempts. Figure~\ref{fig:branch-scalability} compares coverage and token use;
Table~\ref{tab:branch-scalability} reports the complete results.

\begin{table}[!htbp]
\caption{Shared-branch and independent-attempt results. C and E denote
conservative and exploratory workers. Tokens are mean totals per task in
units of $10^4$; $k$ denotes independent attempts and $N$ shared branches.}
\label{tab:branch-scalability}
\centering
\fontsize{10}{11}\selectfont
\setlength{\tabcolsep}{5pt}
\renewcommand{\arraystretch}{1.10}
\begin{tabular}{R{.105}L{.31}L{.15}R{.14}R{.13}R{.165}}
\toprule
$k$ or $N$ & Method & Roles & Solved & Success & Tokens ($10^4$) \\
\midrule
1 & Conservative independent & 1C & 77/200 & 38.5\% & 57.8 \\
1 & Exploratory independent & 1E & 79/200 & 39.5\% & 61.3 \\
2 & Conservative independent & 2C & 91/200 & 45.5\% & 111.9 \\
2 & Exploratory independent & 2E & 101/200 & 50.5\% & 113.4 \\
\rowcolor{gatetreeblue}
2 & GateTree shared & 1C + 1E & 109/200 & 54.5\% & 82.8 \\
3 & Conservative independent & 3C & 96/200 & 48.0\% & 166.6 \\
3 & Exploratory independent & 3E & 106/200 & 53.0\% & 164.9 \\
4 & Conservative independent & 4C & 103/200 & 51.5\% & 219.3 \\
4 & Exploratory independent & 4E & 111/200 & 55.5\% & 219.9 \\
\rowcolor{gatetreeblue}
4 & GateTree shared & 2C + 2E & 118/200 & 59.0\% & 165.8 \\
5 & Conservative independent & 5C & 110/200 & 55.0\% & 274.5 \\
5 & Exploratory independent & 5E & 114/200 & 57.0\% & 274.8 \\
6 & Conservative independent & 6C & 113/200 & 56.5\% & 326.5 \\
6 & Exploratory independent & 6E & 117/200 & 58.5\% & 328.1 \\
7 & Conservative independent & 7C & 115/200 & 57.5\% & 380.0 \\
7 & Exploratory independent & 7E & 121/200 & 60.5\% & 380.7 \\
8 & Conservative independent & 8C & 119/200 & 59.5\% & 436.6 \\
8 & Exploratory independent & 8E & 122/200 & 61.0\% & 436.8 \\
\rowcolor{gatetreeblue}
8 & GateTree shared & 4C + 4E & 125/200 & 62.5\% & 330.9 \\
\bottomrule
\end{tabular}
\end{table}

Shared collaboration improves coverage as GateTree scales from two to eight
branches. Success rises from 54.5\% to 59.0\% and 62.5\%, corresponding to
109, 118, and 125 solved tasks. The gains decrease from 4.5 to 3.5 percentage
points at successive doublings, indicating diminishing returns to additional
branches. At matched counts of two, four, and eight, GateTree exceeds both
independent baselines. Relative to exploratory repetition, the stronger
baseline, its gains are 4.0, 3.5, and 1.5 points, respectively.

Shared collaboration improves both task coverage and token efficiency.
At two branches, GateTree uses 0.828 million tokens per task, compared with
1.134 million for two independent exploratory attempts. At eight branches,
it solves 125 tasks using 3.309 million tokens per task, compared with
122 tasks and 4.368 million tokens for exploratory repetition. The reductions
at matched counts of two, four, and eight are 26.98\%, 24.60\%, and 24.24\%,
respectively. Shared heterogeneous execution thus achieves broader coverage
with fewer tokens than repeating either role independently at all three
matched scales.

The overlap analysis reveals complementary coverage from the two roles.
Exploratory attempts solve more tasks overall, while conservative attempts
contribute additional successes at every scale. For $k=8$, the two roles
share 111 successes, with eight additional tasks solved only by the
conservative role and eleven only by the exploratory role. Their union
covers 130 tasks across sixteen independent attempts. This complementary
coverage explains the value of retaining both strategies as branch count
increases.

\paragraph{Sharing-toggle comparison.}
A separate comparison on the same 200 tasks holds roles, branch-local
planning, verification procedures, and total token-budget settings fixed,
while toggling cross-branch evidence sharing. Without sharing, each branch
uses only local feedback; with sharing, GateAgent supplies peer evidence.
Table~\ref{tab:sharing-roles} reports individual quality and exclusive coverage.
Unlike the independent-attempt series above, this is the sharing-toggle
configuration associated with the component ablation. The two series are
reported separately rather than pooling their independent outcomes.

\begin{table}[!htbp]
\caption{Sharing-toggle results (\%). Exclusive success uses all 200 tasks as
its denominator; C and E denote conservative and exploratory branches.}
\label{tab:sharing-roles}
\centering\fontsize{10}{11}\selectfont\setlength{\tabcolsep}{5pt}
\begin{tabular*}{\linewidth}{@{\extracolsep{\fill}}lrrrrrr}
\toprule
Sharing & C success & E success & Avg. & Pass@2 & C only & E only \\
\midrule
Disabled & 30.00 & 39.00 & 34.50 & 40.50 & 1.50 & 10.50 \\
Enabled & 39.00 & 49.50 & 44.25 & 54.50 & 5.00 & 15.50 \\
\bottomrule
\end{tabular*}
\end{table}

The counts of C-only, E-only, joint successes, and joint failures are
3, 21, 57, and 119 without sharing, and 10, 31, 68, and 91 with sharing.
Individual success increases by 9.00 and 10.50 points, while Avg.\ and
Pass@2 increase by 9.75 and 14.00 points. Both individual quality and
exclusive coverage improve in this setting.
In the separate independent-attempt series, one C and one E attempt
solve 77 and 79 tasks, with 65 shared successes and 12 and 14 exclusive
successes. Their union is 91/200 (45.50\%) using 1.191 million tokens,
versus 109/200 (54.50\%) and 0.828 million tokens for two-branch GateTree.
This latter comparison matches attempt counts and per-branch budgets,
not a strict total-token budget.

\section{Failure-Mode Analysis Protocol and Illustrative Cases}
\label{app:failure-cases}

\label{app:labeling-details}
\begin{table}[!b]
\caption{Problem categories with schematic recovery and unresolved-failure
examples illustrating the labeling criteria.}
\label{tab:taxonomy-cases}
\label{tab:success-cases}
\label{tab:failure-cases}
\centering
\small
\setlength{\tabcolsep}{5pt}
\renewcommand{\arraystretch}{1.16}
\begin{tabular}{@{}
>{\raggedright\arraybackslash}p{.29\linewidth}
>{\raggedright\arraybackslash}p{.33\linewidth}
>{\raggedright\arraybackslash}p{.33\linewidth}@{}}
\toprule
Mode and criterion
& Recovery in a successful run
& Unresolved problem in a failed run \\
\midrule

\textbf{Information governance.}
Unsupported, conflicting, or stale information is shared or reused
without adequate evidence or scope checks.
& A test result is reused after the patch changes. A later check
identifies the revision mismatch, and the corrected candidate passes.
& A stale test result is treated as evidence for a revised patch,
leaving a regression undetected. \\
\addlinespace

\textbf{Execution rework.}
Sharing, implementation, or state reconstruction repeats completed
work without meaningful task progress.
& Both branches repeat an implementation before one reuses a supported
finding and completes the repair.
& Repeated handoffs and reimplementation exhaust the budget without
producing a coherent, validated candidate. \\
\addlinespace

\textbf{Validation and termination.}
Required checks or evidence-based completion are delayed, omitted,
or misinterpreted.
& Unclear completion evidence triggers redundant checks. The run
eventually verifies and submits the valid candidate.
& A passing local test is treated as sufficient validation, while
required behavior remains unchecked and fails evaluation. \\
\addlinespace

\textbf{Implementation errors.}
A candidate follows an incorrect repair direction, modifies the wrong
scope, or introduces faulty behavior.
& An initial patch addresses a symptom. Execution feedback redirects
the repair to the underlying cause, and the final candidate passes.
& Workers retain a symptom-level fix based on an incorrect diagnosis,
and the submitted candidate fails. \\
\addlinespace

\textbf{Tool and environment issues.}
Command, dependency, runner, or workspace faults interrupt execution
or evaluation.
& Test execution fails because of a setup error. The environment is
repaired, and the final candidate passes.
& Persistent workspace or dependency errors prevent the team from
producing a viable submission. \\
\bottomrule
\end{tabular}
\end{table}

We analyze the same 200 SWE-bench Pro tasks for DeLM, AgentFugue, and
GateTree under GLM-5.2 and DeepSeek-V4-Pro-0813, yielding 1,200 complete
framework runs. GPT-5.6 Sol with maximum reasoning effort in Codex first
examines trajectories from 100 tasks per framework and groups recurring
problems into four categories. We then apply these definitions to all runs,
using one binary judgment per category. The resulting categories and
annotations are subsequently reviewed and checked by the authors.
Table~\ref{tab:taxonomy-cases} defines the criteria and gives schematic
examples. Tool and environment issues are included for context but
excluded from the four modes plotted in Figure~\ref{fig:motivation}.

Each judgment covers a complete two-branch run. We mark a mode as present
when either branch shows a qualifying problem, even if the run later recovers
or the other branch succeeds. Labels may overlap: reusing a stale test result
can be an information-governance problem, while failing to recheck the current
revision can also be a validation problem. Labels require evidence of the
specified behavior in the trajectory and record its occurrence within each
outcome group.

Within each model--framework combination, we group runs by final task-level
Pass@2 and divide each mode count by the corresponding outcome-group size.
For example, information-governance problems occur in $31/96=32.29\%$ of
successful GLM-5.2/DeLM runs and $48/104=46.15\%$ of failed runs. The
successful and failed groups therefore have different denominators, and the
four percentages need not sum to 100\%.

\subsection{Independent reannotation}
\label{app:reannotation}
For supplementary analysis, the original 200 tasks are partitioned into
non-overlapping groups of 100 tasks and 600 runs each. The development
partition has 290 successful and 310 failed runs; the validation partition
has 287 successful and 313 failed runs. With category definitions fixed,
GPT-6 ASTRA and Opus5.5 independently reannotate the validation runs.
Table~\ref{tab:reannotation} reports category occurrence and three-way exact
agreement with the original annotations. Exact agreement counts both
unanimous presence and unanimous absence, not majority voting; categories
remain non-exclusive.

\begin{table}[!htbp]
\caption{Validation reannotation: counts and percentages within each outcome
group. Agreement is three-way exact agreement on each binary category.}
\label{tab:reannotation}
\centering\fontsize{9.5}{9.323}\selectfont\setlength{\tabcolsep}{3pt}
\begin{tabular*}{\linewidth}{@{\extracolsep{\fill}}llrrrr}
\toprule
Outcome & Category & Original & ASTRA & Opus & Agreement \\
\midrule
Success ($n=287$) & Information governance & 53 (18.47\%) & 62 (21.60\%) & 46 (16.03\%) & 257 (89.55\%) \\
 & Execution rework & 51 (17.77\%) & 44 (15.33\%) & 60 (20.91\%) & 253 (88.15\%) \\
 & Validation/termination & 38 (13.24\%) & 47 (16.38\%) & 31 (10.80\%) & 256 (89.20\%) \\
 & Implementation errors & 90 (31.36\%) & 84 (29.27\%) & 101 (35.19\%) & 248 (86.41\%) \\
\midrule
Failure ($n=313$) & Information governance & 135 (43.13\%) & 146 (46.65\%) & 128 (40.89\%) & 266 (84.98\%) \\
 & Execution rework & 114 (36.42\%) & 105 (33.55\%) & 126 (40.26\%) & 267 (85.30\%) \\
 & Validation/termination & 147 (46.96\%) & 159 (50.80\%) & 139 (44.41\%) & 261 (83.39\%) \\
 & Implementation errors & 209 (66.77\%) & 198 (63.26\%) & 219 (69.97\%) & 259 (82.75\%) \\
\bottomrule
\end{tabular*}
\end{table}

\begin{table}[!htbp]
\caption{Aggregate occurrence (\%) across successful and failed runs;
each column uses 600 runs.}
\label{tab:reannotation-aggregate}
\centering\fontsize{10}{11}\selectfont\setlength{\tabcolsep}{5pt}
\begin{tabular*}{\linewidth}{@{\extracolsep{\fill}}lrrrr}
\toprule
Category & Dev.: original & Val.: original & Val.: ASTRA & Val.: Opus \\
\midrule
Information governance & 31.17 & 31.33 & 34.67 & 29.00 \\
Execution rework & 27.00 & 27.50 & 24.83 & 31.00 \\
Validation/termination & 31.67 & 30.83 & 34.33 & 28.33 \\
Implementation errors & 50.17 & 49.83 & 47.00 & 53.33 \\
\bottomrule
\end{tabular*}
\end{table}

The reannotations preserve the higher occurrence of all four categories in
failed runs and the highest aggregate occurrence of implementation errors.
Three-way agreement ranges from 82.75\% to 89.55\%.
These supplementary annotations assess reproducibility of the fixed
categories; the original taxonomy remains an exploratory, descriptive analysis.

\FloatBarrier
\subsection{Same-task evidence handling and omissions}
\label{app:omission-audit}
Trajectory reannotation checks whether an earlier test result is incorrectly
reused for a modified patch and whether records are correctly marked disputed
or superseded after contradictory or replacement evidence. These are run-level
checks of same-task governance, not per-delivery or per-update error rates.

For critical evidence omissions, we audit 100 complete runs each for GateTree
and DeLM on the same 100 SWE-bench Pro tasks. An omission requires critical
evidence already in the shared pool that is applicable to the recipient's
current state and deliverable within budget, but not delivered or presented,
with no equivalent information in local context. ASTRA and Opus independently
apply these criteria and identify the evidence and decision steps.

\begin{table}[!htbp]
\caption{Runs containing critical evidence omissions on 100 SWE-bench Pro
tasks per framework. These are run-level occurrence rates.}
\label{tab:omissions}
\centering\fontsize{10}{11}\selectfont\setlength{\tabcolsep}{12pt}
\begin{tabular*}{\linewidth}{@{\extracolsep{\fill}}lrr}
\toprule
Framework & ASTRA & Opus \\
\midrule
DeLM & 24/100 (24.00\%) & 22/100 (22.00\%) \\
GateTree & 9/100 (9.00\%) & 12/100 (12.00\%) \\
\bottomrule
\end{tabular*}
\end{table}

GateTree's run-level omission occurrence is lower by 15 and 10 points,
respectively, consistent with plan- and recipient-aware delivery.
The audit reports run-level occurrence on SWE-bench Pro rather than
per-record error rates or HLE reliability.

\section{Implementation Contract and Scope}
\label{app:implementation}

Algorithm~\ref{alg:gatetree} gives the coordination cycle for two concurrent
branches. The Planner dispatches the initial branch plans. When a Worker
finishes, GateAgent admits available reports and prepares context for that
branch's next planning decision. The revised plan and selected evidence then
go to the Worker. The other branch can continue executing during this cycle.

\begin{algorithm}[!ht]
\caption{GateTree coordination cycle}
\label{alg:gatetree}
\small
\begin{algorithmic}[1]
\Require Task $x$, resource budget $\mathcal B$, delivery budgets $W^A,W^B$
\Ensure Separate submissions from branches that satisfy readiness checks
\State Initialize branches $A,B$ with private states $S^b$ and plans $P^b$
\State $\mathcal A \gets \{A,B\}$; $\mathcal M \gets \emptyset$
\State Set $K^b,z^b\gets\emptyset$ and
       $\mathrm{first}^b\gets\mathrm{true}$ for each branch
\While{resources remain and $\mathcal A\neq\emptyset$}
    \State Wait for an available branch or a worker completion event
    \If{worker $b$ has completed with output $(S',z',R')$}
        \State $S^b\gets S'$; $z^b\gets z'$
        \State Queue report $R'$ for GateAgent and mark $b$ available
    \EndIf
    \State Select an available branch $b\in\mathcal A$
    \If{$\mathrm{first}^b$}
        \State $\mathrm{first}^b\gets\mathrm{false}$
    \Else
                \State $R\gets\Call{CollectReports}{}$
        \State $\mathcal M\gets\Call{Admit}{\mathcal M,R}$
        \State $J^b\gets\Call{Deliver}{\mathcal M,b,\mathrm{planner},\mathrm{review},P^b}$
        \State $P^b\gets\Call{UpdatePlan}{P^b,J^b,z^b}$
        \State $q^b\gets\Call{RecipientScope}{S^b,P^b}$
        \State $\mathcal E^b\gets\Call{Eligible}{\mathcal M,q^b}$
        \State $\mathcal L^b\gets\Call{Rank}{\mathcal E^b,x,P^b,q^b}$
        \State $K^b\gets\Call{Pack}{\mathcal L^b,W^b}$
        \State Record delivery receipts for $K^b$
    \EndIf
    \State $(a^b,U^b)\gets\Call{CheckPlan}{P^b,K^b,S^b,z^b}$
    \If{$a^b=\mathrm{blocked}$}
        \State $z^b\gets\Call{BlockedOutcome}{U^b}$
    \ElsIf{$a^b=\mathrm{submit}$}
        \If{the branch satisfies submission-readiness checks}
            \State Submit the branch's own artifact;
                   $\mathcal A\gets\mathcal A\setminus\{b\}$
        \Else
            \State Record unmet verification obligations in $z^b$
        \EndIf
    \ElsIf{$a^b=\mathrm{stop}$}
        \State $\mathcal A\gets\mathcal A\setminus\{b\}$
    \Else
        \State Dispatch $(S^b,P^b,K^b)$ to worker $b$ and mark it busy
    \EndIf
\EndWhile
\end{algorithmic}
\end{algorithm}

GateAgent admits observations during Worker execution as well as at the
planning events shown in the algorithm. Here, $J^b$ is the Planner review capsule,
and $K^b$ is the Worker execution capsule refreshed during execution.
Delivery checks eligibility, ranks and packs records within the recipient
budget, and records receipts. The scope $q^b$ specifies branch, role, phase,
and artifact revision; for $K^b$, it selects the Worker role and
implementation phase. Plan checks reject unsupported actions and unchanged
failed plans, carrying unmet obligations into the next decision. Submission
requires a valid deliverable, requirement coverage, verification on the
current candidate, and no unresolved validation failure under the configured
checks. The benchmark evaluator separately determines whether the submitted
candidate succeeds.

\subsection{Record admission and lifecycle}
\label{app:gate-management}

For software tasks, record management uses explicit artifact revisions and
evidence metadata. The rules below specify this implementation;
Appendix~\ref{app:hle-evidence} describes how reasoning records are managed
when executable feedback is unavailable.

Each shared record stores its type, content, evidence references, originating
branch, task or artifact scope, repository revision, version, audience,
visibility, and lifecycle status. Admission checks type, non-empty content,
and metadata. FACT, OBSERVED, and PATCH\_SUMMARY records must include evidence
references; recognized private-evaluation signals are excluded. Admission
establishes the record's declared support and permitted use; subsequent
branch reasoning and validation assess its implications for the candidate.

GateAgent reconciles records with matching keys and conflict scope. This
scope usually includes the branch and artifact revision. For cross-branch
facts and observations, the branch is omitted so reports about the same
revision can be compared. Verification reports keep branch scope because
they describe checks on one branch's candidate. Exact duplicates update
duplicate accounting without creating a new item. Conflicting normalized
contents at the same version are retained as disputed records. An accepted
newer version supersedes older live versions; an older incoming version is
rejected as stale. Rejected, disputed, and superseded entries remain
distinguishable in the store and audit history, but ordinary delivery
excludes them. Figure~\ref{fig:overview} depicts the three possible retained
states of a record.

A record version identifies an update to a report. An artifact revision
identifies the candidate on which the evidence was obtained. Changing the
candidate can make an earlier test result inapplicable even if no newer report
has superseded it. An explicitly portable observation may remain useful after
an edit. GateAgent checks revision compatibility at delivery time, allowing
the same stored record to remain eligible for one recipient while being
excluded from another's capsule.

\begin{table}[!htbp]
\caption{Shared-context management: admission and eligibility determine
permitted reuse before relevance-based selection.}
\label{tab:appendix-gate-decisions}
\centering\small
\setlength{\tabcolsep}{5pt}\renewcommand{\arraystretch}{1.16}
\begin{tabular}{@{}>{\raggedright\arraybackslash}p{.20\linewidth}>{\raggedright\arraybackslash}p{.43\linewidth}>{\raggedright\arraybackslash}p{.31\linewidth}@{}}
\toprule
Decision & Condition examined & Consequence \\
\midrule
Admission & Format, declared support, permitted source, and version
consistency. & Accept, reject, deduplicate, dispute, or supersede records. \\
\addlinespace
Applicability & Active status; recipient role, phase, audience, branch,
and compatible revision scope. & Form the permitted candidate set for
this request. \\
\addlinespace
Delivery history & Whether this recipient has already received the
record; bounded retention of high-signal evidence. & Suppress redundant
delivery without changing validity. \\
\addlinespace
Selection & Relevance to the current task and recipient, complementarity,
priority, and the delivery window. & Choose which permitted records to
include now. \\
\addlinespace
Execution validation & Coverage and checks on the receiving branch's
current candidate. & Determine whether further work or verification is
needed before submission. \\
\bottomrule
\end{tabular}
\end{table}

\subsection{Recipient-specific selection and delivery}
\label{app:gate-delivery}

\begin{figure}[!ht]
\centering
\includegraphics[width=\linewidth]{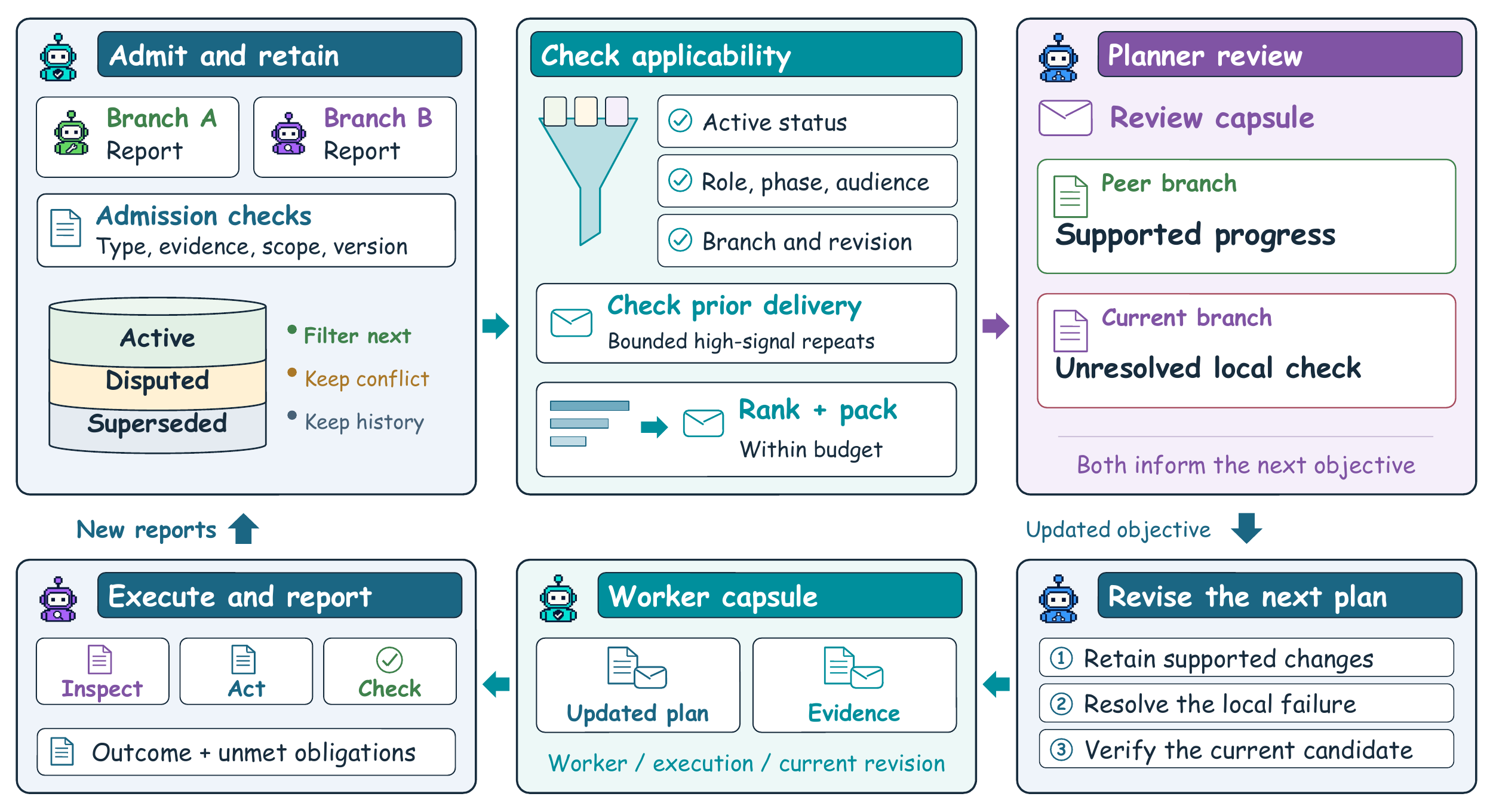}
\caption{GateAgent in subsequent coordination. Active records undergo
recipient and revision checks before review delivery. Supported peer
progress and unresolved local checks inform the revised plan; a separate
Worker capsule carries the updated task and selected evidence into execution.
New reports return to managed context. Disputed and superseded records
remain retained but are excluded from ordinary delivery.}
\label{fig:appendix-gate-cycle}
\end{figure}

Figure~\ref{fig:appendix-gate-cycle} follows admitted records through Planner
review and Worker execution. Each recipient receives a separate capsule, and
new outcomes return to the shared store for later decisions.

For each delivery request, GateAgent checks active status, record types
allowed for the role and phase, audience, revision compatibility, and branch
visibility. Cross-branch delivery also requires permission to share, evidence
references, and either matching or explicitly portable revision scope. Peer
records may have type FACT, OBSERVED, FAIL, or PATCH\_SUMMARY. These checks
define the candidate set for relevance-based selection.

\paragraph{Review and execution capsules.}
The Planner review capsule $J^b$ can combine a peer's supported progress
with the current branch's failed check or unmet requirement. The Planner uses
this information to choose the next objective. GateAgent then forms $K^b$ for
the updated plan, Worker role, execution phase, and current revision. Review
emphasizes evidence for choosing the next objective or verification target;
execution emphasizes evidence for carrying out that decision. Eligible plan
handoffs are prioritized as execution contracts, followed by selected
background evidence.

\paragraph{Selection and fallback.}
After admission and lifecycle updates, the software-task selector receives
eligible records, the current task, and the recipient description. It returns
an ordered list of existing record IDs and a requested delivery budget,
leaving record contents and status unchanged. The budget is clamped to the
configured bounds. Eligible plan handoffs
precede selected background records. Packing follows that order and skips any
item that does not fit, so a smaller later item can still be included.
Appendix~\ref{app:role-instructions} gives the selection prompt and response
checks.

If the model is unavailable or its output fails validation, deterministic
selection orders eligible records by current-task match, plan-handoff status,
evidence strength, explicit priority, type priority, version, and recency.
It then packs records under the same delivery limit. The fixed 2K study holds
this limit constant across selection policies, while the 2K--16K study allows
it to vary within those bounds. Eligibility checks apply in both settings and
in the fallback path.

\paragraph{Delivery history and budget accounting.}
Receipts track delivered record sequences separately for each branch, role,
and recipient identity. Previously delivered items are normally suppressed,
with a reserved part of the window retaining up to three evidence-backed,
high-signal records. This keeps a useful current patch summary or failure
available across successive decisions. A new record version is considered
separately from the earlier version. The receipt ledger tracks recipient
exposure, while record status and the task ledger track evidence state and
requirement completion.

The final capsule may include selected records, retained high-signal evidence,
and task-state information. Planner review can include the task ledger; Worker
execution omits it. An unchanged task-state block is suppressed if the
recipient has already seen it. After assembling the capsule, the renderer
removes trailing records as needed and applies a final text-length check
against the delivery window. This check uses the configured token counter.
The context study uses the DeepSeek tokenizer separately during source
construction. Delivery-window accounting covers the assembled capsule;
total inference accounting also includes private history, prompt instructions,
and subsequent calls.

\subsection{From shared evidence to revised branch plans}
\label{app:planning-coupling}

At initialization, there is no shared execution evidence, so the Planner can
dispatch the initial plans directly. After a Worker returns, GateAgent admits
available reports and supplies a review capsule. The Planner revises that
branch's plan, and GateAgent prepares an execution capsule for the new task.
Each branch advances as its own outcomes become available, retaining its
candidate and submission throughout the cycle.

Plans specify an objective, assumptions with evidence references, intended
actions, expected evidence, and success criteria. Requirements stated in the
task are part of the contract. Inferred file locations, behaviors, and
compatibility claims may require supporting evidence. Plan review checks
required fields and cited references. An unsupported critical premise must be
revised or tested through a bounded read-only probe with an explicit
inspection scope. Both branch strategies follow this rule, connecting
critical assumptions to evidence that the Worker can inspect and assess.

After an incomplete result, the next proposal must address failed checks,
invalid artifacts, remaining requirements, and new evidence while preserving
useful completed work. To detect replay, the implementation compares plan
signatures over the objective, assumption contents, intended steps, expected
evidence, success criteria, and probe constraints. The signature excludes
record IDs and context-version identifiers, so metadata changes preserve
the replay match. This structured comparison is complemented by the Planner
instruction to revise the underlying hypothesis when evidence contradicts it.

For example, branch $A$ may report a supported change to a shared interface
while branch $B$ still has a failing boundary test. An eligible summary from
$A$ can enter $B$'s Planner review alongside the local failure. The revised
plan can retain $B$'s valid changes, target the unresolved behavior, and
require a check on the current candidate. The Worker receives the task and
applicable evidence, executes locally, and returns an outcome. The peer report
directs inspection and verification toward the unresolved behavior in
$B$'s own candidate.

Submission review checks the Worker's completion report against current-candidate
evidence and requirement coverage. Unresolved failures and missing checks return to
planning; a ready branch submits its own candidate for evaluation. Task-ledger
states such as running, validating, and done describe execution progress,
whereas active, disputed, and superseded describe evidence records. The two
state spaces are maintained separately. Branch-local regulators apply revised
evidence to each branch's own plan history, preserving distinct solution paths.

\subsection{Shared evidence without executable feedback: HLE}
\label{app:hle-evidence}

Text-only HLE presents the same coordination problem in a reasoning setting:
a conclusion useful to one branch may depend on an assumption that another
branch has revised. GateTree therefore manages the applicability of shared
arguments as the two answers evolve. Each branch retains its own draft and
reasoning history, while GateAgent uses derivations and critiques to update
shared records and prepare context for subsequent reasoning. No search,
code execution, or test feedback is available.

The original question supplies the common task conditions. Branch records
retain their source and supporting argument, distinguishing derived
conclusions from tentative hypotheses. When GateAgent assesses a critique as
conflicting with an existing claim, it marks that claim disputed; an accepted
revision supersedes the earlier claim. The distinction
matters for planning. A dispute leaves a premise to resolve; a replacement
allows the branch to proceed from the revised claim. Source and format
checks preserve attribution, while the LLM assesses the arguments supporting
these updates.

GateAgent selects context separately for each branch using its current draft,
strategy, and unresolved reasoning needs. If a peer's critique challenges a
premise in the receiving branch's draft, the relevant argument informs the
next plan: reconsider that premise before extending the derivation. An
accepted replacement instead provides a revised basis for continued reasoning.
The branch combines this context with its own draft to update its plan and
answer. Thus, lifecycle management changes which findings remain usable,
and recipient-specific delivery connects those changes to the next reasoning
step. The capsules may overlap when evidence is useful to both branches,
while their candidate answers remain separate.

Branches produce an explanation, answer, and confidence report within the
configured revision budget. Source checks establish attribution, and LLM
review assesses arguments to guide revision. Correctness is evaluated
against the held-out benchmark reference, separately from this internal
review. HLE thus tests evidence-guided collaboration using derivations
and critiques in place of executable feedback.
Table~\ref{tab:hle-mechanism} summarizes how changes in shared reasoning inform
branch decisions.

\begin{table}[!ht]
\centering
\caption{From shared reasoning to branch decisions in HLE.}
\label{tab:hle-mechanism}
\small
\setlength{\tabcolsep}{5pt}
\renewcommand{\arraystretch}{1.16}
\begin{tabular}{@{}>{\raggedright\arraybackslash}p{.25\linewidth}>{\raggedright\arraybackslash}p{.33\linewidth}>{\raggedright\arraybackslash}p{.36\linewidth}@{}}
\toprule
Shared information & GateAgent operation & Role in the next decision \\
\midrule
A critique conflicts with an earlier claim
& Assess the conflict, mark the contested claim disputed, and select an eligible supporting critique.
& Reconsider the affected premise before extending the argument. \\
\addlinespace
An accepted revision replaces a claim
& Mark the earlier record superseded and select the applicable revision.
& Continue from the revised claim rather than its outdated predecessor. \\
\addlinespace
A peer derivation addresses a remaining question
& Select the source-attributed argument for the branch that needs it.
& Incorporate relevant progress into the branch's own plan and answer. \\
\bottomrule
\end{tabular}
\end{table}

\subsection{Token-to-cost conversion}
\label{app:token-cost}
We convert token usage to API-equivalent cost using fixed input and output
rates per million tokens: CNY~3 and CNY~6 for DeepSeek-V4-Pro-0813,
and CNY~8 and CNY~28 for GLM-5.2, respectively. Input tokens use the
cache-miss rate. For input and output token counts $T_{\mathrm{in}}$ and
$T_{\mathrm{out}}$, the corresponding cost in USD is
\[
C_{\mathrm{USD}} =
\frac{p_{\mathrm{in}}T_{\mathrm{in}} +
      p_{\mathrm{out}}T_{\mathrm{out}}}{10^6\times 7.2},
\]
where $p_{\mathrm{in}}$ and $p_{\mathrm{out}}$ are the model-specific rates
in CNY, and the fixed exchange rate is CNY~7.2 per USD.

\section{Role Prompts and Response Formats}
\label{app:role-instructions}

The following boxes reproduce selected SWE-bench Pro implementation
instructions. Placeholders replace runtime values; repeated task text and
command documentation are omitted. Both Workers use the same execution and
reporting interface, with different starting strategies and verification
priorities.

\begingroup
\setlength{\fboxsep}{6pt}
\setlength{\fboxrule}{.6pt}
\newcommand{\GTprompt}[2]{%
\begin{tcolorbox}[breakable,colback=white,colframe=promptteal,
colbacktitle=promptteal,coltitle=black,fonttitle=\normalsize\bfseries,
fontupper=\small,title={#1},title after break={#1 (continued)},
lines before break=4,boxrule=.8pt,arc=7pt,
left=9pt,right=9pt,top=7pt,bottom=7pt,
before skip=9pt,after skip=9pt]
#2
\end{tcolorbox}}

\subsection{Planner: evidence-conditioned decisions}
The Planner receives the task contract, branch profile, remaining budget,
latest branch outcome, adaptive plan state, and a fresh review capsule. The
instruction blocks below give its evidence, replanning, and submission rules.
Repository identifiers and runtime history are supplied at each call. The
Worker executes the delegated task in its branch environment.

\GTprompt{Planner: shared evidence and replanning rules}{
\textbf{Shared evidence}\par
Use FACT/OBSERVED as evidence, TRIED as history, and FAIL to avoid
repeating a known dead end. Treat PATCH\_SUMMARY as a candidate until
locally verified. When delegating near a recorded FAIL, state the
alternative explicitly. Active CLAIMs identify duplicate work.
\par\smallskip
\textbf{Dynamic replanning}\par
\textnormal{next=REVISE}: do not replay the same plan/task. Change the objective
or task\_instruction to address the recorded outcome, issues, and new Gate evidence.
\par\smallskip
\textnormal{next=SUBMIT\_OR\_EXTEND}: submit only when Worker self-test evidence
covers the source fix; otherwise delegate a specifically scoped missing check.
\par\smallskip
Every delegate\_task must be the current best next task, not a stale
continuation. Make each approach falsifiable; contrary evidence must change
the hypothesis, not merely its wording or file list.
\par\smallskip
\textbf{Submission readiness}\par\nobreak
Require a non-empty valid deliverable patch; generated/transient artifacts
and diff-hygiene failures must be corrected before submission.
Require current-revision execution evidence mapped to every externally
observable requirement, plus a relevant boundary/negative case.
A successful but unrelated command is not submission evidence.
\par\smallskip
Preserve the requirement IDs attached to a delegation. Submit only when
every ID is explicitly covered and mapped to an actually run behavioral
command/result. Treat any unresolved check failure or stated unmet
requirement as a replan signal.
\par\smallskip
Replan from structured evidence: failure\_type, failed\_checks,
invalid\_files, requirements\_remaining, blocker, and
recommended\_next\_action. Do not replay an unchanged delegation after an
incomplete or invalid result.
}

\GTprompt{Planner: assumptions, bounded probes, and output constraints}{
Return EXACTLY ONE JSON object and NOTHING else. ``action'' MUST be exactly
``delegate\_task'' or ``submit''. Include a top-level ``plan'' object with:
objective, assumptions, expected\_evidence, and success\_criteria.
Each assumption is
\textnormal{\{"claim": string, "evidence\_ids": [string], "probe": boolean\}}.
\par\smallskip
Both branches are complete solvers. Put uncertain file locations or
implementation details in task\_instruction as things for Worker to verify
before editing; do not promote them to critical plan assumptions without
Gate evidence.
\par\smallskip
Requirements and Interface statements copied directly from TASK are
contract, not assumptions: omit them from assumptions. Any extra
file-location, behavior, or compatibility claim inferred by Planner is an
assumption and must obey the rules below.
\par\smallskip
If any unsupported assumption has ``probe'': true, the plan MUST also
include ``read\_only'': true and a non-empty ``probe\_scope'' listing the
exact files, symbols, tests, or commands the delegation may inspect. The
delegated task must not edit files. Missing or unbounded probe scope is
invalid. Plans that edit code must not rely on an unsupported probe assumption.
\par\smallskip
 task\_instruction may repeat TASK contract and Gate-backed facts. It must
not turn an unsupported Planner inference into an edit requirement or ask
Worker to modify tests. Cite only IDs that actually appear in the Gate
context. Never copy placeholder text.
\par\smallskip
Evidence-backed Gate FACT/OBSERVED takes precedence over unsupported prior
reasoning. If it conflicts with the current plan, verify the cited scope
or revise the task instead of silently ignoring it. If an evidence-gathering
delegation needs no premise, use ``assumptions'': [].
}

The Planner returns the following response structure. \textnormal{task\_instruction}
is required for delegation and \textnormal{reason} for submission;
probe-specific fields apply only when needed.
\par\smallskip
\GTprompt{Planner: response format}{
\small\rmfamily\raggedright
\{\par
\hspace*{1em}"action": "delegate\_task | submit",\par
\hspace*{1em}"reasoning": "<evidence-based decision>",\par
\hspace*{1em}"plan": \{\par
\hspace*{2em}"objective": "<current objective>",\par
\hspace*{2em}"assumptions": [\par
\hspace*{3em}\{"claim": "...", "evidence\_ids": [], "probe": false\}\par
\hspace*{2em}],\par
\hspace*{2em}"expected\_evidence": ["..."], "success\_criteria": ["..."]\par
\hspace*{1em}\},\par
\hspace*{1em}"params": \{\par
\hspace*{2em}"task\_instruction": "...", "context": "...", "reason": "..."\par
\hspace*{1em}\}\par
\}
}

\subsection{Workers: differentiated search, common completion criteria}
The complete strategy prefixes are reproduced below. Each branch produces and
verifies its own candidate, combining independent problem solving with
complementary search priorities.

\GTprompt{Worker strategy prefixes: two complete solvers}{
\begin{minipage}[t]{.48\linewidth}
\raggedright\textbf{A. Conservative}\par\smallskip
INTERNAL BRANCH: CONSERVATIVE COMPLETE SOLVER. Independently produce and
submit a working patch. Prefer a minimal reproduction, verified facts,
the smallest sound source change, and focused tests. State one causal
hypothesis and its cheapest falsifying check before broadening scope.
\end{minipage}\hfill
\begin{minipage}[t]{.48\linewidth}
\raggedright\textbf{B. Exploratory}\par\smallskip
INTERNAL BRANCH: CONTRACT-COVERAGE COMPLETE SOLVER. Independently produce
and submit a working patch. Start from externally observable requirements,
identify integration and boundary risks, then implement the smallest sound
change and verify the affected contract. Use the same repository
architecture. State a causal hypothesis distinct from the obvious/local
path and its cheapest falsifying check before editing.
\end{minipage}
}

\GTprompt{Worker: requirement coverage and verification contract}{
Keep a short checklist of externally observable requirements through
implementation and verification. Inspect direct consumers of changed
shared interfaces or schemas.
\par\smallskip
Before declaring done, leave a real patch and map every item to an actually
run behavioral check. Add a boundary/negative check and, when relevant,
an adjacent build/static/regression check. Run \textnormal{git diff --check}
when available; exclude generated, cache, editor, compiled, and conflict artifacts.
\par\smallskip
For Gate-counted verification, run the test/build/static command directly,
with only an optional leading \textnormal{VAR=value}. Do not hide its exit
status in \textnormal{bash -c}, a pipe to \textnormal{tail}, \textnormal{; echo \$?}, or
\textnormal{||}. For a custom temporary reproduction, run
\textnormal{verify <single focused command>} so Gate can record its exit status.
\par\smallskip
Keep PATCH\_SUMMARY under 600 characters and put bookkeeping first:
\textnormal{covered=... | remaining=... | evidence=... | risk=...}.
If delegation has IDs (R1, R2, \ldots), report every ID, e.g.,
\textnormal{covered=R1,R2} and
\textnormal{evidence=R1:<command/result>; R2:<command/result>}.
This must be a requirement-to-command mapping using current-revision
evidence; predicted, skipped, irrelevant, or stale results do not count.
}

Worker responses contain a brief action rationale in DISCUSSION, an optional
typed NOTE, and one command per COMMAND block, followed by END\_OF\_RESPONSE
with no trailing text. Dependent actions wait for feedback. Notes distinguish
facts, attempted approaches, observations, failures, claims, and patch
summaries. A PATCH\_SUMMARY records the affected files, repair idea, evidence,
covered and remaining requirements, and risks; evidence links requirements to
executed commands and results. A finish command must be the only command in
its response and distinguishes verified completion (done) from progress with
unmet requirements (partial).

\subsection{GateAgent: context selection}
The prompt below implements recipient-specific selection for software tasks.
It receives records admitted under the rules in
Appendix~\ref{app:gate-management} and identifies those needed for the
recipient's next decision. Runtime fields specify the task, recipient,
candidate records, and configured budget bounds.

\GTprompt{GateAgent: semantic selection prompt}{
You are the semantic context-routing Gate for a software-engineering agent.
The records below already passed deterministic security, branch, revision,
audience, and evidence checks. Select the smallest sufficient set for the
current recipient. Prefer verified, current, complementary evidence; retain
failures that prevent repeated mistakes; remove redundant or low-value
history. Never solve the task, rewrite evidence, or invent IDs.
Return JSON only with schema:
\par\smallskip
\textnormal{\{"selected\_ids":["existing-id"],"budget\_tokens":1234\}}.
\par\smallskip
budget\_tokens must be between \textit{floor} and \textit{ceiling};
selected\_ids may be empty only when none of the records helps.
\par\smallskip
\textbf{Runtime suffix:}\par
\textnormal{TASK}: current task\par
\textnormal{RECIPIENT}: role, phase, branch, repository revision\par
\textnormal{SAFE CANDIDATE RECORDS}: ID, type, branch, priority, producer role,
message kind, evidence IDs, and content.
}

\GTprompt{GateAgent: runtime candidate format}{
\rmfamily\raggedright
TASK\par
<current task or delegated objective>\par\smallskip
RECIPIENT\par
role=<role> phase=<phase> branch=<branch>\par
repo\_revision=<current revision>\par\smallskip
SAFE CANDIDATE RECORDS\par
[\par
\hspace*{1em}\{\par
\hspace*{2em}"id": "<existing record ID>", "type": "<record type>",\par
\hspace*{2em}"branch": "<originating branch>", "priority": <priority>,\par
\hspace*{2em}"producer\_role": "<producer role>",\par
\hspace*{2em}"message\_kind": "<message kind>",\par
\hspace*{2em}"evidence\_ids": ["<existing evidence reference>"],\par
\hspace*{2em}"content": "<retained record content>"\par
\hspace*{1em}\}\par
]\par
}

Each object is an eligible candidate. Its branch field identifies the record's
origin; the recipient is specified separately. Returned record IDs select
items for delivery, while evidence IDs within those items refer to supporting
observations. Record contents and lifecycle states are maintained separately;
the selection response specifies only which records to deliver and their
token budget.

The response is validated before packing. Unknown IDs are rejected, repeated
IDs are deduplicated, and the requested budget is clamped to its configured
bounds. A malformed response receives one strict-format retry. Eligible plan
handoffs precede selected background records, subject to the delivery limit.
If parsing, validation, or the model call still fails, deterministic packing
selects from the same eligible set.

\endgroup

\end{document}